\documentclass[a4paper,fleqn]{cas-dc}

\usepackage[numbers,sort&compress]{natbib}   
\usepackage{amsmath,amssymb,graphicx,booktabs,array,multirow}
\usepackage{placeins}   
\newif\ifarxivbuild
\arxivbuildtrue

\begin{document}
\let\WriteBookmarks\relax
\def\floatpagepagefraction{1}
\def\textpagefraction{.001}

\ifarxivbuild
\makeatletter
\newdimen\arxiv@tw \arxiv@tw=\textwidth
\newdimen\arxiv@th \arxiv@th=\textheight
\newdimen\arxiv@cs \arxiv@cs=\columnsep
\newdimen\arxiv@om \arxiv@om=\oddsidemargin
\newdimen\arxiv@em \arxiv@em=\evensidemargin
\newdimen\arxiv@tm \arxiv@tm=\topmargin
\newdimen\arxiv@hh \arxiv@hh=\headheight
\newdimen\arxiv@hsd \arxiv@hsd=\headsep
\newdimen\arxiv@fs \arxiv@fs=\footskip
\newdimen\arxiv@ch \arxiv@ch=\@colht
\newdimen\arxiv@cr \arxiv@cr=\@colroom
\def\arxiv@restorelayout{%
  \global\textwidth=\arxiv@tw
  \global\textheight=\arxiv@th
  \global\vsize=\arxiv@th
  \global\@colht=\arxiv@ch
  \global\@colroom=\arxiv@cr
  \global\columnwidth=\arxiv@tw
  \global\advance\columnwidth-\arxiv@cs
  \global\divide\columnwidth\tw@
  \global\hsize=\columnwidth
  \global\linewidth=\columnwidth
  \global\oddsidemargin=\arxiv@om
  \global\evensidemargin=\arxiv@em
  \global\topmargin=\arxiv@tm
  \global\headheight=\arxiv@hh
  \global\headsep=\arxiv@hsd
  \global\footskip=\arxiv@fs}
\def\arxiv@ready{\@empty}
\def\arxiv@done{\relax}
\global\let\arxiv@state\arxiv@ready
\AddToHook{shipout/before}{%
  \ifx\arxiv@state\arxiv@ready
    \global\let\arxiv@state\arxiv@done
    \arxiv@restorelayout
  \fi}
\newgeometry{left=26mm,right=18.1mm,top=19.5mm,bottom=18.2mm,headsep=12pt,footskip=12pt,columnsep=18pt}
\makeatother
\fi

\shorttitle{Prior shift in disguise: evaluating rare-attack augmentation}
\shortauthors{H. Li and Z. Liu}

\title[mode=title]{Prior Shift in Disguise: Rethinking the Evaluation of Data Augmentation for Rare-Attack Network Intrusion Detection}

\author[1]{Huiheng Li}[
                        orcid=0009-0004-3644-0451]
\credit{Conceptualization, Methodology, Investigation, Data curation, Formal analysis, Software, Writing - original draft}
\cormark[1]
\ead{Huiheng.Li@warwick.ac.uk}

\affiliation[1]{organization={Department of Computer Science, University of Warwick},
                city={Coventry},
                country={UK}}

\author[2]{Zikang Liu}[
                        orcid=0009-0002-7389-6656]
\credit{Methodology, Investigation, Data curation, Formal analysis}
\ead{zikang.liu.2026@smu.edu.sg}

\affiliation[2]{organization={School of Computing and Information Systems, Singapore Management University},
                country={Singapore}}

\cortext[1]{Corresponding author}

\begin{abstract}
Rare attack classes such as web injections, backdoors and worms are the hardest for flow-based network intrusion detectors and have the fewest labelled flows, which has made synthetic training data, most recently from large language models (LLMs), a popular remedy. We show that much of its reported benefit can be produced by the evaluation itself. On CSE-CIC-IDS2018, NF-UNSW-NB15-v3 and CIC-IDS2017, 13--44\% of test flows are copies of training flows unless duplicates are removed, results vary 3 to 13 times more across train/test splits than across training seeds, and on one dataset the entire gain of oversampling is reproduced by shifting the decision threshold of an unaugmented detector. We therefore evaluate augmentation under a protocol with de-duplication, repeated splits, reweighting baselines and a threshold-only baseline, covering 13 rare classes, four tree-ensemble detectors and sources from SMOTE and generic tabular generators to fine-tuned LLMs from two model families. The fine-tuned LLMs generate flows that a classifier can barely distinguish from real ones, yet no generator is consistently better than class weighting or random oversampling; augmentation does not improve PR-AUC and increases benign false positives. A controlled experiment shows that the gains come from a shift of the decision boundary whose benefit depends on the attack prior of the test data. Detection is limited by class overlap, which persists with the full flow features and on an industrial network, and richer features help more than any augmentation. We derive an evaluation checklist for researchers and a decision procedure for operators.
\end{abstract}


\begin{keywords}
Network intrusion detection \sep Rare attacks \sep Evaluation methodology \sep Data augmentation \sep Class imbalance \sep Large language models
\end{keywords}

\maketitle

\section{Introduction}\label{sec:intro}

Flow-based network intrusion detection systems classify the flow records that routers and probes export, and they are increasingly built with machine learning. Their weakest point is the attacks that matter most to a defender and occur least often in the training data. Web injections, backdoors, worms or a single infiltration appear in a capture as a few dozen flows among millions of benign ones, and in the public datasets on which detectors are developed several attack classes have fewer than a hundred distinct training flows~\citep{sharafaldin2018toward,moustafa2015unsw,sarhan2021netflow}. At the same time, a security operations centre works under an alert budget: on a network that exports a million benign flows per day, one false positive per 10,000 flows already means a hundred false alerts per day. A detector that misses rare attacks, or detects them only by flooding its analysts with false alarms, is of little use, however high its overall accuracy.

The usual remedy is to add training data for the rare classes. Interpolation methods such as SMOTE were followed by generative adversarial networks and other deep generators~\citep{karatas2020increasing,dunmore2023survey,xu2019ctgan,borisov2023great}, and most recently by large language models (LLMs), which can be prompted or fine-tuned to write new flow records and have been reported to improve the detection of minority classes~\citep{nakada2024synthetic,przystupa2026llm,kampourakis2026knowledge}. The typical evidence is a detector that scores higher on the rare classes after synthetic flows have been added to its training set. Adopting such a method is not free: a generator has to be trained, validated and rerun whenever the training data change, and for an LLM this means a GPU fine-tuning and sampling pipeline next to a detector that itself trains in seconds on a CPU.

Such evidence is weaker than it looks, for three reasons that concern the evaluation rather than the generator. First, flow exporters emit many identical records, and public datasets are usually split at random without removing them. In CSE-CIC-IDS2018, the 193,360 FTP brute-force flows consist of 54 distinct feature vectors; without de-duplication this is a large, perfectly detected class, and with it a rare class with 12 test flows. Second, rare classes leave so few test flows that the outcome depends on which of them the split happens to select: with four test flows, as for SQL injection in CIC-IDS2017, one flow changes the class's F1 by up to 0.17. Results are nevertheless reported for a single split, with significance tests over training seeds. Third, adding samples of a class also raises its prior in the training set, which by itself moves the decision boundary towards that class. Unless the augmented detector is compared with one that is only reweighted, or whose decision threshold is only shifted, a gain cannot be attributed to the synthetic data~\citep{arp2022dos,sommer2010outside}. Section~\ref{sec:related} shows that such baselines are absent from most studies that report a benefit.

This paper examines how much of the reported benefit of rare-attack augmentation survives an evaluation that controls these three factors. It does not propose a new generator. We study generators of increasing strength, up to LLMs from two model families that we fine-tune and filter with the techniques that gave the most faithful flows, and we treat them as the strongest available test of the idea: if synthetic data help, the most realistic synthetic data should help most. We ask three research questions.

\begin{itemize}
\item \textbf{RQ1.} How much do common evaluation practices (no de-duplication, a single split, no reweighting or threshold baseline) distort results for rare attack classes?
\item \textbf{RQ2.} Under a protocol that controls these practices, does generative augmentation, including fine-tuned LLMs, improve on reweighting?
\item \textbf{RQ3.} Where do the gains and losses of augmentation come from, and what should an operator do instead?
\end{itemize}

\begin{figure*}[t]
  \centering
  \includegraphics[width=\textwidth]{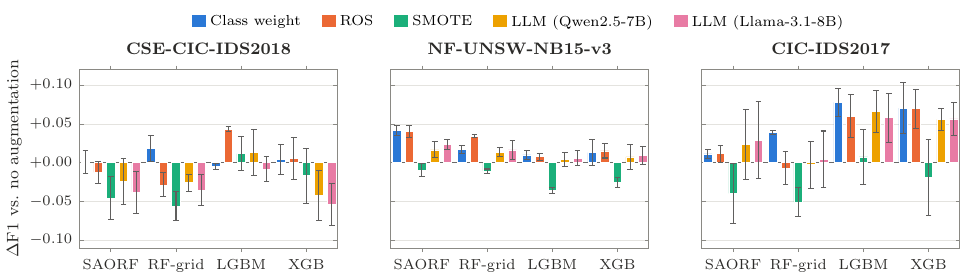}
  \caption{Change in rare-class macro-F1 relative to no augmentation, on three repeated stratified splits of each dataset (each split averaged over five seeds). Bars: mean paired difference across splits; whiskers: its standard deviation across splits. Both LLM sources are the fine-tuned variant with the per-class overlap filter. LGBM = LightGBM, XGB = XGBoost. Decision-rule-only baselines are reported separately on the original split (Fig.~\ref{fig:threshold}).}
  \label{fig:summary}
\end{figure*}

We answer them on three public flow datasets (CSE-CIC-IDS2018, NF-UNSW-NB15-v3 and CIC-IDS2017) and on traffic from an industrial network of twelve hardware devices, with 13 rare attack classes, four tree-ensemble detectors and sources that range from class weighting and random oversampling to SMOTE variants, three generic tabular generators and the two fine-tuned LLMs. Fig.~\ref{fig:summary} summarises the outcome. Reweighting helps on two of the three datasets, and no generator is consistently better than reweighting: the fine-tuned LLMs produce flows that a classifier can barely distinguish from real ones, at a cost in the order of one GPU-hour per dataset and split, yet on repeated splits they are on average 0.011 to 0.019 below class weighting and random oversampling in rare-class macro-F1, do not raise the threshold-free PR-AUC and increase benign false positives. Where reweighting helps most, shifting the decision threshold of the unaugmented detector reproduces its gain without adding a flow or retraining, and exporting richer flow features improves rare-attack detection more than any augmentation.

The contributions of this paper are as follows.

\begin{enumerate}
\item \textbf{Quantified evaluation artefacts.} We measure the effect of duplicated and conflicting flows, of split-to-split variability and of a missing decision-rule baseline on conclusions about rare classes. Without de-duplication, 13--44\% of test flows are copies of training flows; variability across splits is 3 to 13 times that across seeds, and the two largest single-split leads of an LLM in our study disappear on repeated splits (Section~\ref{sec:rq1}).
\item \textbf{An evaluation protocol for rare attack classes.} The protocol combines de-duplication and removal of conflicting flows, repeated stratified splits with generators rebuilt on each split, reweighting baselines, a threshold-only baseline that needs neither new data nor retraining, and reporting of PR-AUC and benign false positives per 10,000 flows (Section~\ref{sec:protocol}). The code and result files are public.\footnote{\url{https://github.com/huihengli/prior-shift-ids}}
\item \textbf{A large-scale test of generative augmentation under this protocol.} Across datasets, detectors and two LLM families, no generator is consistently better than class weighting or random oversampling, and generic tabular generators are worse in every setting (Section~\ref{sec:rq2}).
\item \textbf{Evidence on the mechanism.} PR-AUC analysis, the threshold-only baseline and a controlled experiment with 18 artificially rare classes show that the gains come from a shift of the decision boundary whose sign depends on the attack prior of the test data, and that class overlap, which persists with the full flow features and on the industrial dataset, limits what any rebalancing can achieve (Section~\ref{sec:rq3}).
\item \textbf{Guidance for practice.} We derive an eleven-item checklist for evaluating rare-attack methods and a decision procedure for operators: measure class overlap, improve features before adding data, and set the decision threshold for the attack prior and false-positive budget of the deployment (Section~\ref{sec:guidance}).
\end{enumerate}

The remainder of the paper is organised as follows. Section~\ref{sec:related} reviews related work, and Section~\ref{sec:threat} states the threat model and deployment setting. Section~\ref{sec:protocol} describes the evaluation protocol. Sections~\ref{sec:rq1}, \ref{sec:rq2} and~\ref{sec:rq3} answer RQ1, RQ2 and RQ3. Section~\ref{sec:guidance} gives practical guidance, Section~\ref{sec:discussion} discusses implications and threats to validity, and Section~\ref{sec:conclusion} concludes.

\section{Background and related work}\label{sec:related}

\subsection{Class imbalance as a prior-shift problem}\label{sec:rel-prior}

Remedies for class imbalance act at one of three levels~\citep{he2009learning}. Data-level methods change the training set, by duplicating minority samples (random oversampling, ROS) or by interpolating new ones (SMOTE and its variants~\citep{chawla2002smote,han2005borderline,he2008adasyn,fernandez2018smote}). Algorithm-level methods leave the data unchanged and weight the errors of each class differently~\citep{elkan2001foundations,zhou2006training}. Decision-level methods train on the imbalanced data and correct the outputs afterwards, by rescaling the estimated posteriors to a different class prior~\citep{saerens2002adjusting} or, equivalently for a probabilistic classifier, by shifting its logits~\citep{menon2021longtail,kang2020decoupling}.

The three levels are closer to each other than their names suggest. Duplicating the flows of a class $k$ times and weighting them by $k$ give the class the same total weight in the training objective, and both move the decision boundary in the direction in which a larger prior for that class would move it. Recent theory makes this explicit by treating imbalanced classification as transfer under label shift, from the observed prior to a balanced one, and analyses oversampling, synthetic generation and output reweighting within one framework; in that analysis duplication behaves like additional minority data, whereas interpolation pays a penalty that grows with the dimension~\citep{xia2026imbalance}. A consequence that we use throughout this paper is that a gain obtained by adding minority samples has two possible sources: the samples may carry information about the class that the detector did not have, or they may only have raised its prior. Only the first requires a generator. Section~\ref{sec:threshold} therefore defines baselines that change the prior and nothing else.

\subsection{Synthetic data for rare-attack detection}\label{sec:rel-synth}

Intrusion detection has followed the general development of generative models. SMOTE was reported to increase the detection of rarely encountered attacks on CSE-CIC-IDS2018~\citep{karatas2020increasing}. Generative adversarial networks were then adapted to flow records~\citep{ring2019flow} and to oversampling of minority attack classes, with conditional and Wasserstein variants, multiple generators and hybrid schemes that also undersample benign traffic~\citep{park2022enhanced,ding2022tacgan,ding2023tmggan,kumar2022wcgan,zhao2024enhancing}; a survey lists augmentation of rare classes among the main uses of GANs in this field~\citep{dunmore2023survey}. Generators for packet and header traces follow the same line~\citep{yin2022netshare,jiang2024netdiffusion}. In parallel, generic tabular generators based on GANs and variational autoencoders~\citep{xu2019ctgan}, diffusion~\citep{kotelnikov2023tabddpm} and fine-tuned language models~\citep{borisov2023great} became available as libraries and are now routinely applied to security data.

Large language models are the most recent step. Outside security, an LLM used as an oversampler was reported to outperform ROS, SMOTE and ADASYN on tabular benchmarks, with supporting theory~\citep{nakada2024synthetic}, and a frozen LLM combined with a curation step that discards unhelpful synthetic samples was reported to outperform conventional generators when fewer than a hundred training samples are available~\citep{seedat2024cllm}. For network traffic, LLM-generated samples raised the recall of the malicious class from about 0.78 to 0.84 in one study~\citep{przystupa2026llm}, and LLMs conditioned on protocol documentation and attack semantics, without access to captured samples, produced data on which classifiers reached high F1 on real traffic~\citep{kampourakis2026knowledge}. LLMs are also used as detectors or encoders of traffic rather than as generators~\citep{zhang2025llmtraffic,cui2025trafficllm,meng2023netgpt}; that line of work is outside our scope.

What matters for this paper is how such results are obtained. Table~\ref{tab:related} summarises the evaluation design of representative studies. All of them report the detector trained on the original data, although \citet{wolf2024systematic} note that this is not universal. Beyond that, a new generator is compared with other generators and with interpolation methods such as SMOTE or ADASYN. None of the five intrusion-detection studies that report a benefit or compare resampling methods includes random oversampling, class weighting or a baseline that changes only the decision threshold, although several mention cost-sensitive learning as related work or as future work. The omission matters most where the authors themselves point to it: \citet{przystupa2026llm} attribute the higher recall obtained with LLM-generated samples to a shift of the operating point towards recall, which is the effect a threshold-only baseline would isolate, but they do not test such a baseline. Headline results are reported for one train/test partition. Where cross-validation is used, it serves model selection or a significance test~\citep{kumar2022wcgan,gutierrez2024resampling}, and where runs are repeated, they repeat training on the same partition~\citep{przystupa2026llm}, so the variation due to which rare flows fall into the test set is not measured. The quality of the synthetic data is often supported by fidelity measures that compare synthetic with real samples of the same class. Under such a design, a gain shows that adding samples helped. It cannot show that the samples had to be generated.

\begin{table*}[t]
\centering
\caption{Evaluation design of representative studies of minority-class augmentation. ``No aug.'': the detector trained on the original data is reported; ``ROS'', ``Class wt.'', ``Thr.'': random oversampling, class weighting and a threshold-only (decision-rule) baseline are included; ``Rep.\ spl.'': the reported results are aggregated over more than one train/test split. \checkmark{} yes; -- no or not stated; $\circ$ cross-validation is used for model selection or for a significance test only, and the main results refer to a fixed test set.}
\label{tab:related}
\footnotesize
\setlength{\tabcolsep}{2.4pt}
\begin{tabular}{@{}>{\raggedright\arraybackslash}p{2.9cm}>{\raggedright\arraybackslash}p{3.2cm}>{\raggedright\arraybackslash}p{2.8cm}>{\raggedright\arraybackslash}p{3.0cm}ccccc@{}}
\toprule
Study & Data & Generator(s) & Reported outcome & No aug. & ROS & Class wt. & Thr. & Rep.\ spl. \\
\midrule
\citet{kumar2022wcgan} & NSL-KDD, UNSW-NB15, BoT-IoT & WCGAN-GP & higher precision, recall, F1 & \checkmark & -- & -- & -- & $\circ$ \\
\citet{ding2023tmggan} & CIC-IDS2017, UNSW-NB15 & multi-generator GAN & better than ADASYN and three GAN-based methods & \checkmark & -- & -- & -- & -- \\
\citet{zhao2024enhancing} & CIC-IDS2017 & GAN, WGAN, CTGAN & better detection of scarce attacks & \checkmark & -- & -- & -- & -- \\
\citet{przystupa2026llm} & LUFlow, UNSW-NB15 & LLM (GPT-4o-mini) & malicious-class recall 0.78 $\rightarrow$ 0.84 & \checkmark & -- & -- & -- & -- \\
\citet{nakada2024synthetic} & four tabular benchmarks & LLM & lower loss than ROS, SMOTE, ADASYN & \checkmark & \checkmark & -- & -- & \checkmark \\
\citet{gutierrez2024resampling} & UNSW-NB15 & SMOTE, Borderline-SMOTE, ADASYN, five undersamplers & no consistently best method & \checkmark & -- & -- & -- & $\circ$ \\
\citet{wolf2024systematic} & three NetFlow datasets & C-VAE, C-WGAN, diffusion & no reliable improvement & \checkmark & \checkmark & -- & -- & -- \\
\midrule
This study & three flow datasets, one industrial & CTGAN, TVAE, GReaT, two LLMs & no gain over reweighting & \checkmark & \checkmark & \checkmark & \checkmark & \checkmark \\
\bottomrule
\end{tabular}
\end{table*}

\subsection{Evidence that augmentation is not reliably beneficial}\label{sec:rel-doubt}

Doubts about balancing predate LLMs. In general machine learning, balancing the training data was found to add little for strong classifiers once the decision threshold is tuned~\citep{elor2022smote}, and to distort predicted probabilities without improving discrimination~\citep{vandengoorbergh2022harm}. A recent statistical analysis shows that synthetic minority samples help only when imbalance is the dominant source of error, can hurt otherwise by amplifying the mismatch between generator and data, and that the best amount to add generally differs from full balancing~\citep{ma2026synthetic}.

Within intrusion detection, the two systematic comparisons that we are aware of reach similar conclusions. On UNSW-NB15, no combination of over- and undersampling was consistently best~\citep{gutierrez2024resampling}. \citet{wolf2024systematic} extended the comparison to conditional generative models, six classifiers and three NetFlow datasets and found that most of the 42 resampling combinations lowered performance, that no combination helped one classifier across datasets, and that choosing a different classifier mattered more than resampling. Narrower studies point the same way: in an ablation of GAN objectives, larger augmentation ratios did not uniformly help and tree-based detectors were largely insensitive to them~\citep{debelie2026ablation}, and adding synthetic samples of a rare UNSW-NB15 class raised its recall while lowering precision and macro-F1~\citep{chang2026lsg}.

One explanation offered for such results is class overlap. Experiments over the full range of imbalance and overlap found that performance deteriorates with overlap, whereas imbalance alone does not always have an effect~\citep{vuttipittayamongkol2021overlap,santos2022joint}, and a generator that models the overlap region as a class of its own produces more useful synthetic data than one that ignores it~\citep{dsouza2024overlap}. These studies establish that augmentation is unreliable and that overlap is a plausible reason. They do not include fine-tuned LLM generators, and they do not separate the effect of new samples from that of a changed prior: neither of the two intrusion-detection comparisons includes class weighting or a threshold-only baseline, and neither measures how much its conclusions vary between train/test splits.

\subsection{Evaluation pitfalls and dataset quality in intrusion detection}\label{sec:rel-eval}

That machine learning for network security is easy to evaluate badly has been argued for more than a decade: the base rate of attacks is low, errors are costly and benchmark data rarely resemble the deployment environment~\citep{sommer2010outside}. A systematic review of security papers identified recurring pitfalls, among them sampling bias, data snooping, inappropriate baselines and inappropriate performance measures~\citep{arp2022dos}. For imbalanced problems in particular, measures tied to one decision threshold hide whether a method changes the ranking of samples or only the operating point, which is why precision--recall analysis is recommended~\citep{saito2015precision}, and variation between data splits can exceed the differences that benchmark comparisons report~\citep{bouthillier2021variance}.

The datasets used most often have problems of their own. Re-examination of CIC-IDS2017 uncovered errors in traffic generation, flow construction, feature extraction and labelling, and more than a fifth of the original traces were reconstructed or relabelled in the corrected version~\citep{engelen2021troubleshooting}; later work documented further errors in CIC-IDS2017 and CSE-CIC-IDS2018 and released corrected data~\citep{liu2022error,rosay2022network,lanvin2023errors}. A survey of 89 public datasets catalogues such limitations~\citep{goldschmidt2025datasets}, detectors that are near-perfect within one dataset fall to chance level across datasets~\citep{cantone2024generalization}, and a recent benchmark with corrected labels names rare-class analysis as open~\citep{xin2026benchmark}. This literature is concerned mainly with whether labels and flows are correct.

Duplicate records are an older concern. About 78\% of the training records and 75\% of the test records of KDD Cup 99 were found to be redundant, which biased both learning and evaluation and motivated the de-duplicated NSL-KDD~\citep{tavallaee2009detailed}. \citet{tran2022curation} injected duplicates into the test data of host-based intrusion datasets and observed that the measured performance could be inflated, deflated or unstable, depending on the dataset. These studies concern overall scores of older or host-based data. How duplicated and conflicting flow records in current flow datasets, together with the choice of a single split, affect conclusions about rare classes, which are the classes that augmentation studies target, has to our knowledge not been quantified.

\medskip
\noindent\textbf{Position of this study.} We build on these three lines of work. Compared with systematic evaluations of resampling~\citep{gutierrez2024resampling,wolf2024systematic}, we add fine-tuned LLM generators and, more importantly, baselines that change only class weights or the decision rule, which lets us attribute the gains rather than only record their inconsistency. Compared with studies that report benefits of LLM-generated data~\citep{nakada2024synthetic,seedat2024cllm,przystupa2026llm}, we do not dispute that added samples can raise recall; we ask whether generation is needed for it, under a protocol that can tell the two explanations apart. Compared with critiques of evaluation practice and of datasets~\citep{arp2022dos,engelen2021troubleshooting,liu2022error}, we quantify what the known pitfalls mean for rare attack classes, where a handful of test flows decides the outcome.

\section{Threat model and deployment setting}\label{sec:threat}

\textbf{Setting.} We consider a network intrusion detection system that operates on flow records. A monitoring point (a router, switch or probe) exports one record per bidirectional flow, with header-level and volumetric features such as ports, protocol, duration and packet and byte counts, and no payload. A multi-class detector assigns each flow to the benign class or to one of the known attack classes, and flows assigned to an attack class raise an alert for a human analyst. The detector is trained offline on labelled flows from an earlier capture and applied unchanged afterwards. This is the setting of the public flow datasets and of most detectors built on them.

\textbf{Adversary.} The adversary launches attacks of known types against hosts in the monitored network: brute-force logins, web attacks, scans, denial of service, backdoor or worm traffic. Some of these types are rare in the training data, because they need few flows to succeed or because few instances were captured and labelled. We assume that the adversary does not adapt to the detector. Evasion by crafted flows, poisoning of the training data and attack types that are absent from training (open-set or zero-day detection) are outside our scope. The question we study arises before any of these: whether a detector can recognise known but rare attacks from the few labelled flows available.

\textbf{Defender and cost of errors.} The defender is an operator with a limited capacity for handling alerts. Because benign flows outnumber attack flows by orders of magnitude, even a small false-positive rate produces more false alerts than true ones~\citep{sommer2010outside,arp2022dos}. As an illustration, a network that exports one million benign flows per day generates 100 false alerts per day at one false positive per 10,000 benign flows, and 7,000 at the rate of about 70 per 10,000 that we measure for the rare classes of CIC-IDS2017 (Table~\ref{tab:apfp}), a dataset whose rare classes together have about 600 test flows. A method that raises the recall of a rare class by raising the number of benign flows assigned to it may therefore make the system worse for its operator.

This motivates the three quantities we report (Section~\ref{sec:metrics}). Overall accuracy and macro-averages over all classes are dominated by the frequent classes, so we report the macro-F1 of the rare classes. F1 depends on the decision threshold, so we also report rare-class PR-AUC, which measures how well the detector ranks the flows of a class regardless of the threshold~\citep{saito2015precision}. And because the operator's budget is expressed in alerts, we report the number of benign flows classified as a rare attack per 10,000 benign flows.

\textbf{Training prior and deployment prior.} The proportion of each class in the training data is rarely its proportion in operation. Training sets are assembled from captures in which attacks were staged, frequent classes are subsampled to bound computation (as in our own protocol, Section~\ref{sec:data}), and rare classes are topped up by oversampling or synthesis. In operation, the share of an attack type is unknown, usually much lower than in a curated dataset, and can rise sharply during a campaign. A classifier's decision rule is optimal only for the prior it was trained under; under a different prior, the same scores call for a different threshold~\citep{saerens2002adjusting}. Any method that changes the class proportions of the training set therefore also changes the operating point of the detector, and whether that change helps depends on the prior of the data on which it is evaluated.

Two consequences follow for this paper. An evaluation must separate what a method adds to the detector's ability to discriminate from what it changes in the operating point, which is the purpose of the decision-rule-only baselines of Section~\ref{sec:threshold}. And a gain measured under one test prior need not hold under another; Section~\ref{sec:rq3-controlled} shows that the ranking of methods reverses when the test prior departs from the training prior, and Section~\ref{sec:guidance-deploy} draws the consequences for setting thresholds in deployment.

\section{Evaluation protocol}\label{sec:protocol}

\begin{figure*}[t]
  \centering
  \includegraphics[width=\textwidth]{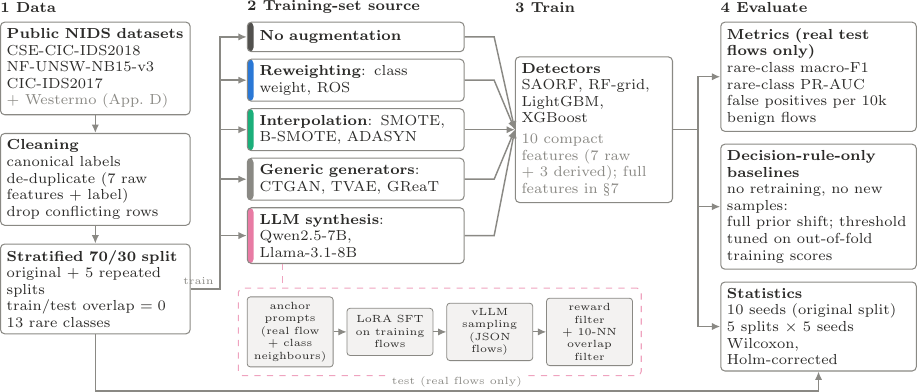}
  \caption{Evaluation protocol. Each dataset is cleaned (canonical labels, de-duplication on the seven raw flow features plus label, removal of feature vectors with conflicting labels) and split 70/30 with stratification, once (original split) and five more times (repeated splits), with zero train/test overlap. Rare classes in the training set are topped up by each source; detectors are trained on the 10 compact features and always evaluated on real test flows only. The decision-rule-only baselines reuse the no-augmentation model. The LLM pipeline (dashed box) is studied as the strongest generator rather than proposed; its DPO/RPO feedback loop and reward ablations are reported in \ref{app:llm}.}
  \label{fig:protocol}
\end{figure*}

The protocol is designed so that every comparison in Sections~\ref{sec:rq1}--\ref{sec:rq3} differs in exactly one factor, the source of the additional rare-class training signal, while the data, features, detectors, hyper-parameters and test flows are held fixed. Fig.~\ref{fig:protocol} gives an overview; Table~\ref{tab:protocol} lists which evaluation artefact each step is meant to remove.

\subsection{Datasets and cleaning}\label{sec:data}

We use three public flow datasets that differ in collection environment and flow exporter: CSE-CIC-IDS2018~\citep{sharafaldin2018toward}, of which we use four capture days (14, 21 and 22 February and 1 March 2018) with brute-force, web, DDoS and infiltration attacks,
the NetFlow~v3 version of UNSW-NB15 (NF-UNSW-NB15-v3)~\citep{moustafa2015unsw,sarhan2021netflow,luay2025temporal}, and CIC-IDS2017~\citep{sharafaldin2018toward}. An industrial network dataset (Westermo~\citep{strandberg2023westermo}) is used as an external check in \ref{app:westermo}.

All three are processed by the same pipeline. Labels are mapped to a canonical name, so that spelling variants of one attack are not treated as different classes. Flows with missing or infinite values, negative counts or zero packets are removed. We then remove exact duplicates on the seven raw flow features plus the label, and finally remove every feature vector that occurs with more than one label, because no detector can classify such flows correctly. De-duplication matters most for exactly the classes this study is about: FTP-BruteForce in CSE-CIC-IDS2018 shrinks from 193,360 records to 41 distinct flows, nearly all of them single-packet, zero-byte connection attempts (Table~\ref{tab:data}).

The cleaned data are split once into a training and a test set (stratified by class, 30\% test, fixed seed). To bound computation, at most 20,000 flows per attack class and 60,000 benign flows are kept on each side; rare classes are always kept in full. Because duplicates are removed before splitting, no flow occurs in both sets; we verified that the train/test intersection on the full feature vector is empty for every split. A class is called \emph{rare} when it has fewer training flows than a dataset-specific threshold (1,000 for CSE-CIC-IDS2018 and CIC-IDS2017, 2,500 for NF-UNSW-NB15-v3), which yields 13 rare classes in total.

Rare classes leave very few test flows (as few as three or four), so the outcome of a single split depends on which flows happen to land in the test set. We therefore create five repeated splits per dataset by re-partitioning the union of the original training and test sets within each class, keeping the per-class training and test sizes of the original split and changing only the membership (seed $= 2026 + r$, $r=1,\dots,5$).

The last column of Table~\ref{tab:data} reports each rare class's \emph{10-NN class purity}: for every real training flow of the class, the fraction of its ten nearest training neighbours (leave-one-out, in the standardised $\log(1+x)$ space of the 10 compact features) that carry the same label, averaged over the class. Purity is our measure of class overlap throughout the paper; a value near one means that the class occupies its own region of feature space, a value well below 0.5 that most of its neighbours belong to other classes.

\begin{table*}[t]
\centering
\caption{Datasets after cleaning and the 13 rare classes (original split). CSE = CSE-CIC-IDS2018, NF = NF-UNSW-NB15-v3, CIC = CIC-IDS2017. Train/test flows are after the per-class caps. Purity: mean 10-NN class purity of the real training flows in the 10-feature space.}
\label{tab:data}
\small
\setlength{\tabcolsep}{4pt}
\begin{tabular}{@{}lrrrrr@{}}
\toprule
\multicolumn{6}{@{}l}{\emph{(a) Cleaning}}\\
Dataset & Raw flows & Distinct after & Conflicting & Train & Test \\
 & & de-dup. & rows removed & flows & flows \\
\midrule
CSE-CIC-IDS2018 & 3,476,837 & 2,189,483 & 40,276 & 121,400 & 120,364 \\
NF-UNSW-NB15-v3 & 2,365,424 & 1,013,225 & 8,384 & 110,646 & 83,766 \\
CIC-IDS2017     & 3,119,345 & 2,236,677 & 3,189 & 142,058 & 129,453 \\
\bottomrule
\end{tabular}

\medskip
\begin{tabular}{@{}llrrr@{}}
\toprule
\multicolumn{5}{@{}l}{\emph{(b) Rare classes}}\\
Dataset & Class & Train & Test & Purity \\
\midrule
CSE & Web-BruteForce & 101 & 43 & 0.91 \\
 & Web-XSS & 43 & 19 & 0.82 \\
 & FTP-BruteForce & 29 & 12 & 0.87 \\
 & Web-SQLi & 16 & 7 & 0.32 \\
\midrule
NF & Backdoor & 2,204 & 945 & 0.13 \\
 & Shellcode & 1,383 & 592 & 0.60 \\
 & Analysis & 857 & 367 & 0.32 \\
 & Worms & 99 & 42 & 0.27 \\
\midrule
CIC & Web-BruteForce & 954 & 409 & 0.55 \\
 & Web-XSS & 435 & 186 & 0.30 \\
 & Infiltration & 25 & 11 & 0.36 \\
 & Web-SQLi & 11 & 4 & 0.07 \\
 & Heartbleed & 8 & 3 & 0.70$^{a}$ \\
\bottomrule
\end{tabular}

\smallskip
{\raggedright\footnotesize $^{a}$ Heartbleed is fully separable (all flows use TCP port 444), but with eight training flows the leave-one-out purity at $k=10$ cannot exceed $7/10$.\par}
\end{table*}

\subsection{Features}\label{sec:features}

All sources are compared on one compact feature space of ten features: seven raw flow features available in every exporter (destination port, IANA protocol number, flow duration in microseconds, forward and backward packet counts, forward and backward payload bytes) and three derived rates (bytes per second, packets per second and mean packet size). The derived features are always recomputed from the raw ones, for real and synthetic flows alike, so that a generator cannot produce internally inconsistent records. We chose this space for two reasons. First, every generator studied, including the LLM, can produce it reliably, and the validity of each generated record can be checked exactly (Section~\ref{sec:sources}). The full feature sets contain dozens of statistics that the exporter computes from the packets of a flow (per-direction means, extremes and standard deviations of packet sizes and inter-arrival times, flag counts, rates). These fields constrain one another, and a generator that writes them one by one has no packet sequence from which to compute them, so the consistency of a generated record can be neither guaranteed nor fully verified. Second, a low-dimensional space is the favourable case for a generator: fidelity becomes harder to reach as the dimension grows, so a comparison in ten dimensions gives synthetic data its best chance. NetFlow durations are converted from milliseconds to microseconds.

Because a compact space could itself create class overlap, Section~\ref{sec:rq3} repeats the comparison of no augmentation, reweighting and SMOTE on the full feature sets of the original files (73, 50 and 74 numerical features for CSE-CIC-IDS2018, NF-UNSW-NB15-v3 and CIC-IDS2017), excluding identifiers such as IP addresses, source ports, timestamps and flow IDs. The full-feature data contain exactly the same flows and splits as the compact data. The LLM sources exist only for the compact features; Section~\ref{sec:threats} discusses this limitation.

\subsection{Detectors}\label{sec:detectors}

We use four tree-ensemble detectors, the model family that remains strongest on tabular data of this kind~\citep{grinsztajn2022tree}: a random forest~\citep{breiman2001random} tuned by simulated annealing~\citep{kirkpatrick1983optimization} (SAORF), a random forest tuned by grid search (RF-grid), LightGBM~\citep{ke2017lightgbm} and XGBoost~\citep{chen2016xgboost}. Both random forests search the same space (number of trees 50--400, maximum depth 5--40, minimum samples per split 2--20 and per leaf 1--10, fraction of features per split 0.2--1.0) with the same budget of 40 evaluations of 3-fold stratified cross-validated macro-F1 on a class-stratified subsample of at most 30,000 training flows, repeated for three seeds; the best configuration across seeds is kept. LightGBM uses 300 trees, 63 leaves, learning rate 0.05, at least five samples per leaf and L2 regularisation 1.0 (its defaults diverge numerically on classes with fewer than ten samples); XGBoost uses 300 trees of depth 8 with learning rate 0.1. Simulated annealing is only one of several tuning methods we compared and is not the best of them (\ref{app:detectors}); SAORF is included because it is the strongest random-forest configuration on the main dataset.

Hyper-parameters are tuned once, on the original training split without any augmentation, and then shared by all sources and all repeated splits. Retuning per source would confound the source with the tuning outcome. Because the repeated splits re-partition the same flows, their test sets overlap the original training set on which the hyper-parameters were chosen; this affects all sources equally and therefore does not favour any of them.

\subsection{Sources of rare-class training signal}\label{sec:sources}

Each rare class $c$ with $n_c$ real training flows is brought to a target size $T$ (500 for CSE-CIC-IDS2018, 3,000 for NF-UNSW-NB15-v3, 1,000 for CIC-IDS2017), by adding $\max(0, T-n_c)$ samples or by an equivalent reweighting. The added samples are drawn per seed from a pool of candidates generated once per source; the real training flows and the test set are identical for all sources.

\textbf{No augmentation and reweighting.} The baseline trains on the real data only. \emph{Class weight} keeps the real data and weights each flow of rare class $c$ by $\max(T, n_c)/n_c$, which gives the class the same effective weight as random oversampling to $T$. \emph{Random oversampling} (ROS) duplicates real flows of the class.

\textbf{Interpolation.} SMOTE~\citep{chawla2002smote}, Borderline-SMOTE~\citep{han2005borderline} and ADASYN~\citep{he2008adasyn} interpolate between a flow and its same-class neighbours ($k=\min(5, n_c-1)$) in the $\log(1+x)$ space of the seven raw features. Where ADASYN is undefined because a class has no neighbours of other classes (Heartbleed), that class falls back to SMOTE.

\textbf{Generic tabular generators.} CTGAN and TVAE~\citep{xu2019ctgan} (SDV implementation~\citep{patki2016sdv}, 300 epochs) are trained on a class-stratified subsample of at most 3,000 flows per class, in which rare classes are replicated to at least 1,000 rows so that label-conditional sampling succeeds, and sampled conditionally on the rare label. GReaT~\citep{borisov2023great} fine-tunes a small language model (distilgpt2, 100 epochs) on textual encodings of the rows. None of the three was tuned beyond its defaults; they are included as representatives of widely used generators, not as upper bounds.

\textbf{LLM synthesis.} We study an LLM pipeline built with the techniques that the literature and our own preliminary runs suggested would give the most faithful flows. It is applied to two instruction-tuned model families of similar size, Qwen2.5-7B-Instruct~\citep{qwen2025qwen25} and Llama-3.1-8B-Instruct~\citep{grattafiori2024llama3}, with identical prompts, data and hyper-parameters.

\emph{Prompting.} Each prompt names the class, gives a one-line description of the attack and the meaning and physical constraints of the seven raw fields, shows three real flows of the class as JSON objects, and asks for one new, different flow in the same format. Early runs in which the three examples were drawn at random lost whole modes of multi-modal classes: for Web-XSS, whose real flows are either a few packets or about two hundred, the model produced only the long mode. We therefore use \emph{anchor prompts}: every real training flow serves in turn as an anchor, and the examples are the anchor plus two of its four nearest same-class neighbours, in random order, so that each prompt describes a single local mode and the prompts cover the modes in proportion to the real data.

\emph{Fine-tuning.} The model is adapted with LoRA~\citep{hu2022lora} (rank 16, $\alpha=32$, dropout 0.05, all attention and MLP projections; one epoch, learning rate $10^{-4}$, effective batch size 16). The fine-tuning set uses training flows only: each real flow of a rare class appears at most twice as a target, with three of its six nearest same-class neighbours as examples, and 300 such examples are drawn for every other class. A preliminary configuration with twenty repetitions per rare flow and three epochs made the model reproduce training flows almost verbatim (Section~\ref{sec:rq2}), which this setting avoids.

\emph{Sampling.} Candidates are generated with vLLM~\citep{kwon2023vllm} (temperature 0.9, top-$p$ 0.95, four samples per prompt; 3,000 candidates per rare class for CSE-CIC-IDS2018 and CIC-IDS2017 and 6,000 for NF-UNSW-NB15-v3). An output is parsed as the first JSON object it contains and is \emph{valid} if all seven fields are present and the record satisfies the physical constraints: port in $[0, 65535]$, protocol in $\{0, 1, 6, 17\}$, non-negative counts and duration, at least one packet, at most 65,535 payload bytes per packet in each direction, and no port for protocol 0.

\emph{Filtering.} Each valid candidate $x$ of class $c$ receives the reward
\begin{equation}
R(x) = 0.3 + 0.3\,R_{\mathrm{fid}}(x) + 0.4\,R_{\mathrm{hard}}(x) - 0.5\,P_{\mathrm{mem}}(x),
\label{eq:reward}
\end{equation}
where $R_{\mathrm{fid}}(x) = \exp\!\big(-\max(0, \bar d_5(x)/\tau_c - 1)\big)\,(0.5 + 0.5\,\pi_5(x))$ combines the mean distance $\bar d_5$ to the five nearest real flows of class $c$, relative to the 95th percentile $\tau_c$ of the same distance among real flows, with the fraction $\pi_5$ of the five nearest real training flows that belong to $c$; $R_{\mathrm{hard}}(x) = (1-p_D(c\mid x))\,R_{\mathrm{fid}}(x)$ rewards faithful flows that the current detector $D$ (SAORF trained on the real data) still misclassifies; and $P_{\mathrm{mem}}(x)=1$ if the distance to the nearest real training flow is below the 1st percentile of nearest-neighbour distances among real flows of the class, i.e.\ the candidate is a near-copy. Invalid candidates receive $R=0$. A candidate is accepted if it is valid, not a near-copy and not a duplicate of another candidate, $R(x)\ge 0.5$, and it passes an \emph{overlap filter}: its 10-NN purity with respect to the real training flows (computed as in Table~\ref{tab:data}) must be at least $\tau$. A candidate that fails the overlap filter also receives $R_{\mathrm{hard}}=0$, because otherwise flows that sit inside another class's region would be rewarded precisely for being misclassified. Finally, every accepted candidate is assigned to its nearest real flow of the class, and at most $\lceil (T_{\max}-n_c)/n_c \rceil$ candidates per real flow are kept (highest reward first), so that the accepted set preserves the modal proportions of the real class.

We report three variants of the overlap filter: a uniform threshold $\tau=0.5$, no overlap filter, and a per-class threshold $\tau_c=\min(0.5, \mathrm{median}_c)$, where $\mathrm{median}_c$ is the median 10-NN purity of the real flows of class $c$; the last keeps synthetic flows at least as pure as a typical real flow of the class without demanding more purity than the class itself has. The per-class variant is the default in the main results; the others are reported where they change a conclusion. Section~\ref{sec:rq2} and \ref{app:llm} also report an untuned (few-shot) model and a detector-feedback loop that uses Eq.~\eqref{eq:reward} to build preference pairs for DPO~\citep{rafailov2023dpo} with an added likelihood term (RPO~\citep{pang2024irpo}).

For each repeated split, the fine-tuning set, the model and the generated candidates are rebuilt from that split's training flows, so no test flow enters a prompt or the fine-tuning data. Because this is expensive, the LLM sources are evaluated on the first three repeated splits; all paired comparisons that involve an LLM source use the same three splits. All fine-tuning ran on a single NVIDIA A10 (24\,GB) per run, and sampling used one vLLM instance per GPU.

\subsection{Decision-rule-only baselines}\label{sec:threshold}

If a source improves rare-class F1 only by moving the decision boundary towards the rare class, the same improvement should be obtainable without new samples and without retraining. We test this with two baselines that take the class-probability estimates $\hat p(k\mid x)$ of the no-augmentation model and change only the decision rule,
\begin{equation}
\begin{aligned}
\hat y(x) &= \arg\max_k\, w_k^{\alpha}\, \hat p(k\mid x),\\
w_k &= \begin{cases} \max(T, n_k)/n_k & \text{if } k \text{ is rare},\\ 1 & \text{otherwise.}\end{cases}
\end{aligned}
\label{eq:prior}
\end{equation}
With $\alpha=1$ (\emph{full prior shift}), Eq.~\eqref{eq:prior} is the Bayes-optimal adjustment for a training prior in which every rare class has been raised to $T$~\citep{saerens2002adjusting,menon2021longtail}, i.e.\ the decision-rule counterpart of class weighting or ROS. The \emph{threshold-only} baseline chooses $\alpha\in\{0, 0.25, 0.5, 0.75, 1, 1.25, 1.5, 2\}$ by maximising rare-class macro-F1 on out-of-fold predictions of a 3-fold split of the training set, without access to the test set. Both baselines leave the scores, and therefore PR-AUC, unchanged. Because they require out-of-fold predictions, they were run on the original split only.

\subsection{Metrics and statistical analysis}\label{sec:metrics}

All metrics are computed on real test flows only. The primary metric is \emph{rare-class macro-F1}: the unweighted mean, over the rare classes of a dataset, of each class's F1 in the multi-class prediction. Because F1 depends on the decision threshold, we also report \emph{rare-class PR-AUC}, the mean over rare classes of the one-versus-rest average precision of the predicted class probability~\citep{saito2015precision}, which measures how well a detector ranks rare-class flows independently of where the threshold is placed. As an operational measure we report the number of benign test flows, per 10,000, that are predicted as any rare class.

On the original split every configuration is trained with ten seeds, which change the detector's randomness and the draw of added samples (LightGBM and XGBoost are deterministic given the data, so their seed-to-seed variation comes only from the draw). Sources are compared to a reference with two-sided Wilcoxon signed-rank tests over the ten paired seeds~\citep{wilcoxon1945individual,demsar2006statistical}; with ten pairs the smallest attainable $p$ is 0.002. Holm's correction~\citep{holm1979simple} is applied within a family of main comparisons fixed before the analysis (no augmentation, class weight, ROS, SMOTE and the LLM variants), and uncorrected $p$ values are reported for ablations and intermediate variants.

Seeds capture training randomness but not the uncertainty about which flows end up in a small test set, which Section~\ref{sec:rq1} shows to be several times larger. Our main results therefore use the repeated splits: each split is first averaged over five seeds, and we report the mean and the standard deviation across splits together with the number of splits in which a source beats the reference. With three to five splits we do not compute significance tests across splits; a source is described as consistently better than a reference only if it is better on every split.

\begin{table}[t]
\centering
\caption{Protocol steps and the evaluation artefacts they address.}
\label{tab:protocol}
\small
\begin{tabular}{@{}>{\raggedright\arraybackslash}p{0.33\linewidth}>{\raggedright\arraybackslash}p{0.37\linewidth}>{\raggedright\arraybackslash}p{0.2\linewidth}@{}}
\toprule
Step & Artefact it removes & Evidence \\
\midrule
De-duplication and removal of conflicting rows before splitting & Identical flows in training and test; classes inflated by copies; unresolvable conflicting labels & Table~\ref{tab:dup}, \S\ref{sec:rq1-dup} \\
Repeated splits with fixed per-class sizes & Conclusions driven by which few flows form the test set & Fig.~\ref{fig:variance} \\
Shared hyper-parameters for all sources & Source effect confounded with tuning & \S\ref{sec:detectors} \\
Class-weight and decision-rule-only baselines & Gains that only move the decision boundary credited to new data & Fig.~\ref{fig:threshold} \\
Rare-class PR-AUC and benign false positives & Recall gains bought with precision; threshold-dependent F1 & Figs.~\ref{fig:threshold}, \ref{fig:controlled} \\
Real-only test set; LLM rebuilt per split & Synthetic or test information leaking into evaluation & \S\ref{sec:sources} \\
Purity reported per class & Unexplained differences between classes & Fig.~\ref{fig:perclass} \\
\bottomrule
\end{tabular}
\end{table}

\section{Evaluation artefacts in rare-attack detection}\label{sec:rq1}

Three practices are common in published evaluations of augmentation for intrusion detection: flows are split at random without removing duplicates, a single train/test split is reported with significance tests over training seeds, and the augmented detector is compared only with the unaugmented one. This section measures what each practice does to the rare-class conclusions on our three datasets. Each subsection changes one practice and keeps the rest of the protocol of Section~\ref{sec:protocol}.

\subsection{Duplicates and conflicting labels change what is being measured}\label{sec:rq1-dup}

Flow exporters emit many identical records: repeated connection attempts, retransmitted scans and short failed sessions produce the same seven raw features again and again. To measure what this does to an evaluation, we rebuilt each dataset in three ways and split each version with the same stratified procedure and per-class caps as in Section~\ref{sec:data}, on five split seeds: \emph{no de-duplication} (the cleaned flows as exported, the common practice), \emph{de-duplication only} (identical feature vectors with the same label merged, vectors with conflicting labels kept), and our \emph{protocol} (de-duplication and removal of conflicting vectors). We train LightGBM with the shared settings of Section~\ref{sec:detectors} and a default random forest (100 trees) on each version and evaluate on the corresponding test set, always for the 13 rare classes of Table~\ref{tab:data}. These five splits are generated for this comparison only and differ from the repeated splits used elsewhere. Table~\ref{tab:dup} summarises the results.

\begin{table*}[t]
\centering
\caption{Effect of duplicates and conflicting labels (5 stratified splits; mean $\pm$ standard deviation across splits). Leaked: share of test flows whose seven raw features and label occur in the training set, for all test flows and for rare-class test flows, without de-duplication. Rare-class macro-F1 for the three ways of building the dataset: no de-duplication (None), de-duplication only (Dedup.), and de-duplication with removal of conflicting vectors (Protocol).}
\label{tab:dup}
\small
\setlength{\tabcolsep}{3.5pt}
\begin{tabular}{@{}llccccc@{}}
\toprule
 & & \multicolumn{2}{c}{Leaked (None)} & \multicolumn{3}{c}{Rare-class macro-F1} \\
\cmidrule(lr){3-4}\cmidrule(l){5-7}
Dataset & Detector & All & Rare & None & Dedup. & Protocol \\
\midrule
CSE & LightGBM & \multirow{2}{*}{34.2\%} & \multirow{2}{*}{99.5\%} & $0.744 \pm 0.022$ & $0.663 \pm 0.054$ & $0.831 \pm 0.024$ \\
    & RF       &  &  & $0.716 \pm 0.032$ & $0.636 \pm 0.054$ & $0.856 \pm 0.047$ \\
\midrule
NF  & LightGBM & \multirow{2}{*}{43.5\%} & \multirow{2}{*}{14.3\%} & $0.446 \pm 0.014$ & $0.439 \pm 0.021$ & $0.450 \pm 0.022$ \\
    & RF       &  &  & $0.452 \pm 0.014$ & $0.442 \pm 0.013$ & $0.469 \pm 0.021$ \\
\midrule
CIC & LightGBM & \multirow{2}{*}{13.1\%} & \multirow{2}{*}{4.4\%} & $0.518 \pm 0.047$ & $0.581 \pm 0.072$ & $0.608 \pm 0.023$ \\
    & RF       &  &  & $0.573 \pm 0.035$ & $0.610 \pm 0.051$ & $0.622 \pm 0.031$ \\
\bottomrule
\end{tabular}
\end{table*}

Without de-duplication, 34\%, 44\% and 13\% of all test flows on CSE-CIC-IDS2018, NF-UNSW-NB15-v3 and CIC-IDS2017 have an exact copy, with the same label, in the training set. Part of every reported score is therefore a lookup, and a generator or oversampler that reproduces training flows is rewarded on the test set for doing so. The extreme case is FTP-BruteForce on CSE-CIC-IDS2018: its 193,360 flows collapse to 54 distinct feature vectors, almost all single-packet, zero-byte flows lasting a few tens of microseconds. Without de-duplication it is not a rare class at all; it fills the per-class cap with 20,000 test flows, 99.97\% of which occur verbatim in training, and is detected with an F1 of 1.00. Under the protocol it has 29 training and 12 test flows and an F1 of 0.87 (both averaged over detectors and splits).

Duplicates are not the only problem. A sizeable share of the distinct rare-class vectors also occur with another label: 22--36\% for the four rare classes of CSE-CIC-IDS2018 (mostly Benign, DDoS-HOIC and Infiltration), 12--13\% for Backdoor and Shellcode on NF-UNSW-NB15-v3 (Exploits, Fuzzers and Reconnaissance), and 5 of the 20 Web-SQLi vectors on CIC-IDS2017 (Web-BruteForce and Benign). No detector that sees only these features can classify such flows correctly. Keeping them (de-duplication only) gives the lowest rare-class F1 on CSE-CIC-IDS2018, for example 0.62 instead of 0.95 for Web-BruteForce, and on CSE-CIC-IDS2018 and CIC-IDS2017 it also makes the scores more variable across splits.

The net effect on rare-class macro-F1 is therefore not a uniform inflation. Without any cleaning, the score is lower than under the protocol on CSE-CIC-IDS2018 (by 0.05 to 0.20 on each split) and on CIC-IDS2017 (on 9 of 10 split-detector pairs), and within the split-to-split variability on NF-UNSW-NB15-v3, because trivially easy copies and unresolvable conflicts pull in opposite directions. What changes consistently is the object being measured: which classes count as rare, how many test flows they have, and which of them look hard. An augmentation gain measured on uncleaned data mixes these effects with any real change in the detector. The protocol removes both artefacts; the price, which we state explicitly, is that its scores refer to flows whose features determine their label.

\subsection{A single split hides most of the variability}\label{sec:rq1-split}

The rare classes have few test flows: 7 to 43 per class on CSE-CIC-IDS2018 and as few as 3 and 4 on CIC-IDS2017 (Table~\ref{tab:data}). A change of one correctly detected flow in a 4-flow class moves that class's F1 by up to about 0.17, and therefore the rare-class macro-F1 by several hundredths. Which flows end up in the test set is decided by the split, not by the training seed, so seed-to-seed variability does not capture this uncertainty.

\begin{figure*}[t]
  \centering
  \includegraphics[width=\textwidth]{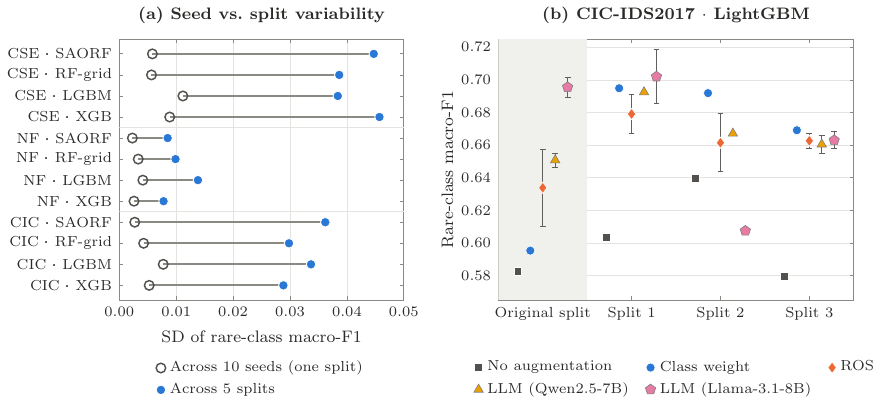}
  \caption{(a) Standard deviation of rare-class macro-F1 across 10 seeds on the original split versus across 5 repeated splits (5 seeds each), averaged over no augmentation, class weight, ROS and SMOTE; split-to-split variability is 3.0--13.3 times (median 4.8) the seed-to-seed variability. (b) Rare-class macro-F1 for CIC-IDS2017 with LightGBM on the original split (shaded; 10 seeds) and on three repeated splits (5 seeds each); whiskers show the standard deviation across seeds. The LLM sources shown are the variants that led on the original split (Qwen: per-class overlap filter; Llama: uniform overlap filter, $+0.100$ over class weight, $p=0.002$); neither lead holds on the repeated splits.}
  \label{fig:variance}
\end{figure*}

Fig.~\ref{fig:variance}(a) compares the two sources of variability for the four detectors. On each dataset and detector, we take the standard deviation of rare-class macro-F1 across ten seeds on the original split and across the five repeated splits (each averaged over five seeds), and average it over no augmentation, class weight, ROS and SMOTE. The standard deviation across splits ranges from 0.008 to 0.046 and is 3.0 to 13.3 times (median 4.8) the standard deviation across seeds. The ratio is smallest on NF-UNSW-NB15-v3 (3--4 times), whose rare test classes contain 42 to 945 flows, and largest on CSE-CIC-IDS2018 and CIC-IDS2017, whose smallest rare classes have fewer than 20 test flows. The seed-level standard deviation is also a lower bound in a second sense: LightGBM and XGBoost are deterministic under no augmentation and class weighting, so their seed-to-seed variability is zero.

The consequence is that a difference can be significant over seeds on one split and absent on others. Fig.~\ref{fig:variance}(b) shows the two clearest cases, both on CIC-IDS2017 with LightGBM. On the original split, the Qwen-generated flows reach a rare-class macro-F1 of 0.651, above ROS (0.634, $p=0.049$ before correction), and the Llama-generated flows with the uniform overlap filter reach 0.696, the largest lead of any LLM source in the study: 0.062 above ROS and 0.100 above class weighting, with $p=0.002$ against both. Read alone, the second result would support the claim that a fine-tuned LLM substantially improves rare-attack detection. With 10 seeds, however, $p=0.002$ is the smallest value a two-sided Wilcoxon test can return; it only says that all ten seeds agree on this split. When the LLM is fine-tuned again on each of three repeated splits, the Llama variant averages 0.658 and the Qwen variant 0.673, both below class weighting (0.685). The Llama variant beats class weighting on one of the three splits and the Qwen variant on none.

The same instability affects the baselines. On the original split of CIC-IDS2017, the unaugmented RF-grid detector reaches 0.687, the best value of any source for that detector; its mean over the five repeated splits is 0.590, below class weighting (0.625). On CSE-CIC-IDS2018, the original split suggests that no augmentation is best for every detector, but on the repeated splits this holds only for the two random-forest detectors; with LightGBM, ROS beats no augmentation on four of five splits. For these reasons the main results in Section~\ref{sec:rq2} are reported as means and standard deviations over repeated splits with per-split win counts, and single-split $p$-values are used only within the original split.

\subsection{Without a decision-rule baseline, reweighting looks like new information}\label{sec:rq1-threshold}

ROS, class weighting and every generator in this study change two things at once: the information available about the rare class and the class prior seen by the detector. The second change alone moves the decision boundary in favour of the rare classes. An evaluation that compares an augmented detector only with the unaugmented one cannot tell the two apart.

The threshold-only baseline cvps (Section~\ref{sec:threshold}) separates them. It keeps the unaugmented model, adds no flows and does not retrain; it only rescales the rare-class probabilities by $(T/n_c)^{\alpha}$, with $\alpha$ chosen on out-of-fold training predictions. On NF-UNSW-NB15-v3, cvps matches ROS on all four detectors: 0.526 versus 0.527 with SAORF, 0.513 versus 0.516 with RF-grid, 0.499 versus 0.508 with LightGBM and 0.480 versus 0.489 with XGBoost (rare-class macro-F1 on the original split; Wilcoxon $p=0.56$, $0.49$, $0.065$ and $0.11$). In other words, on this dataset the entire gain of random oversampling over no augmentation (0.019 to 0.034) can be obtained by moving the decision threshold of a model that never saw an additional flow. On CSE-CIC-IDS2018, where no augmentation is already strong and ROS lowers rare-class F1 on all four detectors of the original split, cvps selects small values of $\alpha$ and stays at or slightly below the unaugmented model ($-0.005$ to $-0.031$).

CIC-IDS2017 is the exception. There, cvps does not reproduce the gain of ROS with SAORF (0.606 versus 0.634, $p=0.002$) or with LightGBM, and the gap with RF-grid is not significant (0.661 versus 0.671, $p=0.22$). Most of the CIC-IDS2017 gain comes from Web-XSS, for which the out-of-fold predictions on the training set select an $\alpha$ that turns out to be too small for the test set. The magnitude of the shift also matters: the full prior shift ps ($\alpha=1$), which rescales the probabilities by the nominal top-up ratio, is harmful on all three datasets (for example 0.610 to 0.261 with SAORF on CIC-IDS2017). Reweighting therefore acts as a moderate, not a full, prior shift. Section~\ref{sec:rq3} analyses this mechanism with PR-AUC and a controlled experiment (Figs.~\ref{fig:threshold} and~\ref{fig:controlled}).

\subsection{Summary of findings}

Common evaluation practices distort rare-attack results in ways that are large compared with the effects augmentation papers report. Without de-duplication, between 13\% and 44\% of test flows are copies of training flows, one ``rare'' class becomes a common and trivially detected one, and up to a third of a rare class's distinct flows carry conflicting labels; the resulting change in rare-class macro-F1 reaches 0.20 and its sign depends on the dataset. On a single split, the standard deviation across splits is 3 to 13 times that across seeds, and the two largest LLM leads in our study (up to 0.100 over class weighting, $p=0.002$ over seeds) disappear when the split changes. Without a decision-rule baseline, a gain obtained purely by moving the threshold, as with ROS on NF-UNSW-NB15-v3, is indistinguishable from a gain due to new information. Each of these artefacts can produce an apparent augmentation benefit on its own; the evaluation in the following sections controls all three.

\section{Generative augmentation versus reweighting}\label{sec:rq2}

We now compare the sources of Section~\ref{sec:sources} under the full protocol. The reference is not the unaugmented detector but reweighting: class weighting and ROS give the rare classes the same weight as the generators do, without adding any new flow. A generator is useful only if it beats them. The main comparison uses the three repeated splits on which both LLMs were fine-tuned again (Section~\ref{sec:metrics}); the generic tabular generators, which were not rerun per split, are compared on the original split in Section~\ref{sec:rq2-generic}.

\subsection{Main comparison on repeated splits}\label{sec:rq2-main}

Table~\ref{tab:main} reports rare-class macro-F1 for every dataset and detector, and Fig.~\ref{fig:summary} shows the same results as paired differences from no augmentation. Both LLM sources are the fine-tuned variant with the per-class overlap filter, the variant with the best fidelity on all three datasets (Section~\ref{sec:rq2-fidelity}).

\begin{table*}[t]
\centering
\caption{Rare-class macro-F1 on three repeated splits (each split averaged over five seeds; mean $\pm$ standard deviation across splits). Qwen and Llama: fine-tuned LLM with the per-class overlap filter, fine-tuned again on each split. LGBM = LightGBM, XGB = XGBoost. Bold: best mean in the row. The last two columns give the number of splits (out of 3) on which Qwen\,/\,Llama is above class weighting (CW) and above ROS.}
\label{tab:main}
\footnotesize
\setlength{\tabcolsep}{3pt}
\begin{tabular}{@{}llcccccccc@{}}
\toprule
 & & \multicolumn{6}{c}{Rare-class macro-F1} & \multicolumn{2}{c}{LLM wins (Q\,/\,L)} \\
\cmidrule(lr){3-8}\cmidrule(l){9-10}
Data & Detector & None & CW & ROS & SMOTE & Qwen & Llama & vs CW & vs ROS \\
\midrule
CSE & SAORF & \textbf{0.862}{\scriptsize\,$\pm$.038} & \textbf{0.862}{\scriptsize\,$\pm$.051} & 0.849{\scriptsize\,$\pm$.050} & 0.816{\scriptsize\,$\pm$.042} & 0.838{\scriptsize\,$\pm$.032} & 0.824{\scriptsize\,$\pm$.028} & 1\,/\,1 & 1\,/\,1 \\
 & RF-grid & 0.835{\scriptsize\,$\pm$.029} & \textbf{0.854}{\scriptsize\,$\pm$.039} & 0.807{\scriptsize\,$\pm$.037} & 0.779{\scriptsize\,$\pm$.021} & 0.809{\scriptsize\,$\pm$.021} & 0.799{\scriptsize\,$\pm$.016} & 0\,/\,0 & 1\,/\,1 \\
 & LGBM & 0.795{\scriptsize\,$\pm$.032} & 0.790{\scriptsize\,$\pm$.033} & \textbf{0.838}{\scriptsize\,$\pm$.029} & 0.807{\scriptsize\,$\pm$.022} & 0.808{\scriptsize\,$\pm$.040} & 0.787{\scriptsize\,$\pm$.025} & 2\,/\,2 & 1\,/\,0 \\
 & XGB & 0.830{\scriptsize\,$\pm$.029} & 0.834{\scriptsize\,$\pm$.024} & \textbf{0.835}{\scriptsize\,$\pm$.020} & 0.813{\scriptsize\,$\pm$.028} & 0.788{\scriptsize\,$\pm$.031} & 0.776{\scriptsize\,$\pm$.023} & 0\,/\,0 & 0\,/\,0 \\
\midrule
NF & SAORF & 0.473{\scriptsize\,$\pm$.012} & \textbf{0.515}{\scriptsize\,$\pm$.006} & 0.513{\scriptsize\,$\pm$.005} & 0.463{\scriptsize\,$\pm$.009} & 0.490{\scriptsize\,$\pm$.008} & 0.496{\scriptsize\,$\pm$.010} & 0\,/\,0 & 0\,/\,0 \\
 & RF-grid & 0.470{\scriptsize\,$\pm$.011} & 0.487{\scriptsize\,$\pm$.008} & \textbf{0.504}{\scriptsize\,$\pm$.011} & 0.459{\scriptsize\,$\pm$.010} & 0.484{\scriptsize\,$\pm$.007} & 0.487{\scriptsize\,$\pm$.009} & 0\,/\,2 & 0\,/\,0 \\
 & LGBM & 0.471{\scriptsize\,$\pm$.007} & \textbf{0.481}{\scriptsize\,$\pm$.008} & 0.479{\scriptsize\,$\pm$.009} & 0.435{\scriptsize\,$\pm$.011} & 0.476{\scriptsize\,$\pm$.006} & 0.477{\scriptsize\,$\pm$.006} & 0\,/\,2 & 2\,/\,2 \\
 & XGB & 0.461{\scriptsize\,$\pm$.011} & 0.474{\scriptsize\,$\pm$.007} & \textbf{0.476}{\scriptsize\,$\pm$.003} & 0.435{\scriptsize\,$\pm$.007} & 0.469{\scriptsize\,$\pm$.008} & 0.471{\scriptsize\,$\pm$.001} & 1\,/\,1 & 1\,/\,0 \\
\midrule
CIC & SAORF & 0.651{\scriptsize\,$\pm$.037} & 0.663{\scriptsize\,$\pm$.041} & 0.663{\scriptsize\,$\pm$.048} & 0.612{\scriptsize\,$\pm$.002} & 0.675{\scriptsize\,$\pm$.016} & \textbf{0.680}{\scriptsize\,$\pm$.016} & 2\,/\,1 & 2\,/\,1 \\
 & RF-grid & 0.591{\scriptsize\,$\pm$.009} & \textbf{0.630}{\scriptsize\,$\pm$.011} & 0.584{\scriptsize\,$\pm$.022} & 0.540{\scriptsize\,$\pm$.012} & 0.589{\scriptsize\,$\pm$.024} & 0.596{\scriptsize\,$\pm$.030} & 1\,/\,1 & 2\,/\,2 \\
 & LGBM & 0.608{\scriptsize\,$\pm$.025} & \textbf{0.685}{\scriptsize\,$\pm$.011} & 0.668{\scriptsize\,$\pm$.008} & 0.615{\scriptsize\,$\pm$.011} & 0.673{\scriptsize\,$\pm$.014} & 0.666{\scriptsize\,$\pm$.040} & 0\,/\,1 & 2\,/\,2 \\
 & XGB & 0.618{\scriptsize\,$\pm$.031} & \textbf{0.688}{\scriptsize\,$\pm$.004} & \textbf{0.688}{\scriptsize\,$\pm$.006} & 0.599{\scriptsize\,$\pm$.018} & 0.674{\scriptsize\,$\pm$.020} & 0.674{\scriptsize\,$\pm$.017} & 1\,/\,1 & 1\,/\,1 \\
\bottomrule
\end{tabular}
\end{table*}

The three datasets behave differently, and no single source is best everywhere. On CSE-CIC-IDS2018, no augmentation or class weighting is best for the two random forests and ROS for the two boosted detectors (by 0.001 over class weighting with XGBoost); no source is better than no augmentation across all detectors, which matches the near-separability of three of its four rare classes. On NF-UNSW-NB15-v3, reweighting is best on all four detectors: the better of class weighting and ROS improves on no augmentation by 0.010 to 0.042 and does so on every split. On CIC-IDS2017, class weighting improves on no augmentation by 0.01 to 0.08 with every detector and ROS with three of the four; class weighting is the best or tied best source for three detectors.

Neither LLM is consistently better than reweighting. Across the 12 dataset-detector combinations, neither model beats class weighting or ROS on all three splits; the best record is two of three splits. On average the Qwen-generated flows are 0.016 below class weighting and 0.011 below ROS, and the Llama-generated flows 0.019 and 0.014 below. The pattern within each dataset is the same for both models. On CSE-CIC-IDS2018 they fall below no augmentation for three (Qwen) and all four (Llama) detectors (0.788 to 0.838 for Qwen and 0.776 to 0.824 for Llama, against 0.795 to 0.862). On NF-UNSW-NB15-v3 they improve on no augmentation (two or three splits out of three) but remain 0.001 to 0.025 below class weighting and 0.002 to 0.024 below ROS. On CIC-IDS2017 they are level with reweighting; their largest advantage, with SAORF, is within one split-to-split standard deviation and holds on only one or two of the three splits. The difference between the two LLMs is smaller than the difference between either of them and reweighting. These conclusions do not depend on the overlap filter. For the two other variants of each LLM (uniform threshold and no overlap constraint), 2 of the 48 Llama comparisons with class weighting or ROS, and 1 of the 24 Qwen comparisons with ROS, are won on all three splits; with no true difference one would expect one in eight, and none of these variants beats both references on every split. SMOTE is below no augmentation in 10 of the 12 combinations.

Rare-class F1 at the default decision rule is only part of the picture. Table~\ref{tab:apfp} reports the threshold-free PR-AUC and the benign false-positive rate, averaged over the four detectors. No source improves PR-AUC by more than 0.005 over no augmentation on any dataset; ROS, SMOTE and both LLMs lower it on CSE-CIC-IDS2018 and NF-UNSW-NB15-v3. All sources raise the number of benign flows flagged as a rare attack, and on the two datasets with low false-positive rates the generators raise it most: on CSE-CIC-IDS2018 from 0.91 to 1.70 (Qwen) and 1.98 (Llama) per 10,000 benign flows, and on NF-UNSW-NB15-v3 from 1.55 to 2.33 and 2.30, against 1.14 and 1.89 for class weighting. A detector trained on synthetic flows thus ranks the rare attacks no better than before and pays for its recall with more false alarms, a combination that Section~\ref{sec:rq3} traces to a shift of the decision boundary.

\begin{table}[t]
\centering
\caption{Rare-class PR-AUC and benign flows classified as a rare attack (per 10,000 benign test flows), mean over the four detectors and three repeated splits.}
\label{tab:apfp}
\small
\setlength{\tabcolsep}{3.2pt}
\begin{tabular}{@{}lcccccc@{}}
\toprule
 & None & CW & ROS & SMOTE & Qwen & Llama \\
\midrule
\multicolumn{7}{@{}l}{\emph{Rare-class PR-AUC}} \\
CSE & \textbf{0.854} & 0.850 & 0.843 & 0.851 & 0.846 & 0.836 \\
NF  & 0.479 & \textbf{0.481} & 0.476 & 0.460 & 0.454 & 0.460 \\
CIC & 0.653 & 0.654 & 0.642 & 0.612 & \textbf{0.658} & 0.652 \\
\midrule
\multicolumn{7}{@{}l}{\emph{Benign false positives per 10k}} \\
CSE & \textbf{0.91} & 1.14 & 1.45 & 2.24 & 1.70 & 1.98 \\
NF  & \textbf{1.55} & 1.89 & 1.74 & 2.05 & 2.33 & 2.30 \\
CIC & \textbf{70.8} & 72.0 & 72.5 & 74.6 & 71.2 & 72.5 \\
\bottomrule
\end{tabular}
\end{table}

\subsection{Generic tabular generators}\label{sec:rq2-generic}

CTGAN, TVAE and GReaT were evaluated on the original split with ten seeds. All three are worse than ROS in all 36 dataset-detector combinations (Wilcoxon $p \le 0.01$), and their mean is below that of no augmentation in all 36 as well. The deficit relative to ROS is 0.02--0.30 for CTGAN, 0.06--0.33 for TVAE and 0.04--0.18 for GReaT, largest on CIC-IDS2017 (0.12--0.33). We did not tune these generators beyond their default settings (Section~\ref{sec:sources}), and GReaT uses a much smaller language model than our LLM pipeline; they are included to show where off-the-shelf generators stand, not as the basis of the main conclusion, which rests on the fine-tuned LLMs.

\subsection{Fidelity is not the bottleneck}\label{sec:rq2-fidelity}

A natural explanation for these results would be that the synthetic flows are simply not realistic enough. Table~\ref{tab:fidelity} rules this out. For each rare class we compare the synthetic flows with the real training flows of the same class in the standardised log space of the seven raw features: a classifier two-sample test (C2ST; the cross-validated AUC of a random forest that separates real from synthetic flows, 0.5 meaning indistinguishable), the memorisation rate (share of synthetic flows closer to a training flow than the 1st percentile of real nearest-neighbour distances) and train-on-synthetic, test-on-real F1 (TSTR; the class's real training flows are replaced by synthetic ones and a default random forest is evaluated on the real test set). Values are averaged over the rare classes on the original split.

\begin{table*}[t]
\centering
\caption{Fidelity of the generated rare-class flows (original split, mean over rare classes). C2ST: AUC of a classifier separating real from synthetic flows (0.5 = indistinguishable; ROS falls below 0.5 because it copies training flows). Mem.: share of synthetic flows that are near-copies of training flows. TSTR: rare-class F1 on real test flows when the class's real training flows are replaced by synthetic ones. LLMs: fine-tuned with the per-class overlap filter unless marked ``no FT''.}
\label{tab:fidelity}
\small
\setlength{\tabcolsep}{4pt}
\begin{tabular}{@{}lccccccccc@{}}
\toprule
 & \multicolumn{3}{c}{CSE-CIC-IDS2018} & \multicolumn{3}{c}{NF-UNSW-NB15-v3} & \multicolumn{3}{c}{CIC-IDS2017} \\
\cmidrule(lr){2-4}\cmidrule(lr){5-7}\cmidrule(l){8-10}
Source & C2ST & Mem. & TSTR & C2ST & Mem. & TSTR & C2ST & Mem. & TSTR \\
\midrule
ROS            & 0.19 & 1.00 & \textbf{0.83} & 0.37 & 1.00 & \textbf{0.50} & 0.38 & 1.00 & \textbf{0.61} \\
SMOTE          & 0.32 & 0.29 & 0.82 & 0.44 & 0.15 & 0.46 & 0.39 & 0.10 & 0.53 \\
CTGAN          & 0.82 & 0.11 & 0.74 & 0.98 & 0.00 & 0.17 & 0.87 & 0.02 & 0.38 \\
TVAE           & 0.85 & 0.09 & 0.63 & 0.97 & 0.00 & 0.16 & 0.86 & 0.04 & 0.32 \\
GReaT          & 0.95 & 0.18 & 0.40 & 0.85 & 0.05 & 0.22 & 0.96 & 0.07 & 0.36 \\
Qwen (no FT)   & 0.88 & 0.00 & 0.70 & 0.97 & 0.00 & 0.17 & 0.78 & 0.00 & 0.40 \\
Llama (no FT)  & 0.97 & 0.00 & 0.72 & 0.93 & 0.00 & 0.09 & 0.94 & 0.00 & 0.51 \\
Qwen           & \textbf{0.53} & 0.00 & 0.75 & \textbf{0.54} & 0.00 & 0.48 & \textbf{0.55} & 0.00 & 0.59 \\
Llama          & \textbf{0.52} & 0.00 & 0.76 & \textbf{0.55} & 0.00 & 0.48 & \textbf{0.55} & 0.00 & 0.59 \\
\bottomrule
\end{tabular}
\end{table*}

After fine-tuning, the flows generated by both LLMs are close to indistinguishable from real flows (C2ST 0.52--0.55) and none of them is a near-copy of a training flow. Every other generator is easy to tell apart (C2ST 0.82--0.98), and TVAE and GReaT spread their samples 3.7 to 7.7 times as widely as the real data on two of the datasets. Fine-tuning is what makes the difference: without it, both LLMs mostly produce valid flow records, but their distributions are as easy to distinguish as those of CTGAN (C2ST 0.78--0.97). The fine-tuned LLMs, the most faithful generators, are also the generators that lose least against reweighting.

Yet even the most faithful generator does not reach the TSTR of ROS on any dataset, and, as shown above, does not beat reweighting as augmentation. The two LLM families are almost identical on every fidelity metric, so this is not a property of one model. Once synthetic flows are as realistic as real ones, a detector trained on them is at best as good as a detector trained on more copies of the real ones, which is what ROS provides.

\subsection{Why the most faithful generator still does not help}\label{sec:rq2-why}

\begin{figure*}[t]
  \centering
  \includegraphics[width=0.92\textwidth]{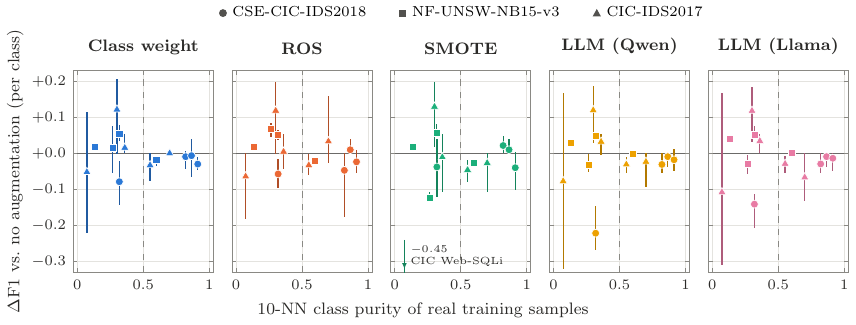}
  \caption{Per-class change in F1 relative to no augmentation versus the 10-NN class purity of the real training samples, for the 13 rare classes on the original split (10 seeds). Markers: mean over the four detectors; vertical lines: range across detectors; marker shape: dataset. The dashed line marks purity 0.5. One value lies outside the axis (SMOTE on CIC-IDS2017 Web-SQLi, $-0.45$, arrow). Both LLM sources use the per-class overlap filter.}
  \label{fig:perclass}
\end{figure*}

Fig.~\ref{fig:perclass} breaks the comparison down by rare class, against the 10-NN class purity of the real training flows (Table~\ref{tab:data}). Purity is not a significant predictor of the gain of any source with any detector (Spearman's $\rho$ over the 13 classes, all $p \ge 0.08$), but the classes fall into three groups that explain the aggregate results.

\emph{Separable classes} (purity above 0.8: FTP-BruteForce, Web-BruteForce and Web-XSS on CSE-CIC-IDS2018) are already detected with F1 around 0.95, and no source improves them; the mean change ranges from $-0.05$ to $+0.02$. \emph{Overlapping classes with hundreds of training flows} (Web-XSS on CIC-IDS2017, Analysis and Backdoor on NF-UNSW-NB15-v3) gain, but all five sources gain by about the same amount: $+0.12$ for Web-XSS, $+0.05$ for Analysis and $+0.02$ to $+0.04$ for Backdoor. Whether the extra weight comes from copies, interpolations or LLM-generated flows makes no difference, which is what one expects if the gain comes from the weight itself. \emph{Overlapping classes with very few flows} (Web-SQLi with 16 and 11 training flows, Worms with 99) are where the sources differ, and the generators lose most: on CSE-CIC-IDS2018 Web-SQLi the Qwen and Llama flows lower F1 by 0.22 and 0.14 against 0.06 for ROS, SMOTE lowers CIC-IDS2017 Web-SQLi by 0.45, and on Worms ROS gains 0.07 while both LLMs and SMOTE lose.

The losses on the smallest classes show why fidelity does not help. Real Web-SQLi flows on CSE-CIC-IDS2018 have a purity of 0.32: two thirds of their nearest neighbours belong to other classes. A generator that reproduces this distribution faithfully also reproduces its overlap, and every synthetic flow placed in the overlap region claims part of it for the rare class. Even after the per-class overlap filter, the accepted synthetic Web-SQLi flows have a purity of only 0.47. The detector then labels more Benign and Web-BruteForce flows as Web-SQLi; in the unfiltered fine-tuned run on CSE-CIC-IDS2018 (one seed of SAORF), the number of false Web-SQLi alarms rose from 1 to 20 while recall improved by a single flow (\ref{app:llm}). ROS cannot create new flows in the overlap region; it only reweights existing ones, which limits the damage.

Detector feedback does not change this. Rewarding samples that the detector misclassifies favours exactly the out-of-class flows that cause the false alarms. In an earlier version of the reward in which the hardness term was not tied to fidelity, removing it gave one of the best variants in the ablation on CSE-CIC-IDS2018; this is why $R_{\mathrm{hard}}$ in Eq.~\eqref{eq:reward} is multiplied by $R_{\mathrm{fid}}$ (\ref{app:llm}). The DPO/RPO feedback loop barely moves the generator: its preference pairs come mostly from the memorisation penalty rather than from detector feedback (removing that penalty reduced them from 730--1,045 to 116 in the first round), and after three rounds with the overlap filter it reaches 0.793--0.829 on the original split of CSE-CIC-IDS2018, against 0.791--0.842 for the fine-tuned model without the loop and 0.821--0.853 for no augmentation. On CSE-CIC-IDS2018 the overlap filter raises every LLM source by 0.04--0.09 over its unfiltered version, but it removes damage rather than adding signal. Adding more synthetic flows makes things worse: on CSE-CIC-IDS2018 with SAORF, topping each rare class up to 500 flows instead of 100 lowers the filtered fine-tuned source from 0.869 to 0.833 (the value of 100 was selected after seeing test results and is reported only to show the direction of the effect).

\subsection{Summary of findings}

Under the protocol, no generative source is consistently better than reweighting. CTGAN, TVAE and GReaT are worse than ROS in every combination. LLMs from two model families, fine-tuned to produce flows that a classifier can barely tell from real ones and that contain no memorised copies, beat class weighting or ROS on at most two of three splits in any combination, are on average 0.011 to 0.019 below them, do not raise PR-AUC and increase benign false positives. Where augmentation helps at all, on overlapping classes with enough real flows, every source helps by the same amount; where the sources differ, on tiny overlapping classes, the generators do the most harm. The limiting factor is not how realistic the synthetic flows are but how much the rare classes overlap with other classes in the feature space, which Section~\ref{sec:rq3} examines directly.

\section{Where the gains come from: decision boundaries and class overlap}\label{sec:rq3}

Sections~\ref{sec:rq1} and~\ref{sec:rq2} showed that augmentation gains, where they exist, are matched by reweighting and on NF-UNSW-NB15-v3 even by a threshold change alone. This section tests the explanation directly. If augmentation and reweighting only move the decision boundary towards the rare classes, three things should hold: the threshold-free ranking quality should not change; the benefit should depend on the class prior at test time; and no amount of rebalancing should overcome overlap that is present in the data. We examine each in turn and then check the conclusions on an industrial network.

\subsection{Gains move the decision boundary, not the ranking}\label{sec:rq3-threshold}

\begin{figure*}[t]
  \centering
  \includegraphics[width=\textwidth]{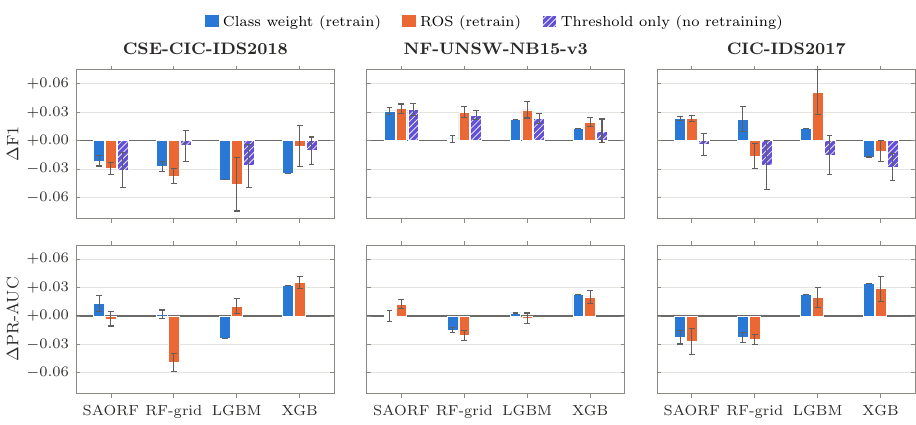}
  \caption{Decision-rule-only baseline versus reweighting on the original split (10 seeds). Top: change in rare-class macro-F1 relative to no augmentation; bottom: change in rare-class PR-AUC. Class weight and ROS retrain the detector; the threshold-only baseline (hatched) keeps the no-augmentation model and rescales the rare-class probabilities by $(T/n_c)^{\alpha}$, with $\alpha$ chosen on out-of-fold training predictions. Because it does not change the scores, its $\Delta$PR-AUC is zero by construction and is not drawn. Whiskers: standard deviation of the paired difference across seeds (zero for the deterministic LightGBM and XGBoost models under class weighting).}
  \label{fig:threshold}
\end{figure*}

Fig.~\ref{fig:threshold} sets the change in rare-class macro-F1 obtained by class weighting and ROS next to the change in rare-class PR-AUC, on the original split. PR-AUC summarises how well the detector ranks rare-class flows above all others, independently of where the threshold lies. If reweighting taught the detector something new about the rare classes, the two changes should go together. They do not. The changes in PR-AUC are small (at most 0.05 in absolute value), of both signs, and unrelated to the changes in F1: across the 24 combinations of the two sources, three datasets and four detectors, the Spearman correlation between $\Delta$F1 and $\Delta$PR-AUC is $-0.04$ ($p=0.86$). On NF-UNSW-NB15-v3 with RF-grid, for example, ROS raises F1 by 0.030 while lowering PR-AUC by 0.020; on CIC-IDS2017 with SAORF, both sources raise F1 by 0.023 and lower PR-AUC by 0.023 and 0.027. The exception is the boosted detectors: with XGBoost both sources raise PR-AUC by 0.02--0.04 on all three datasets, and with LightGBM by about 0.02 on CIC-IDS2017, so for these detectors reweighting also changes the ranking somewhat. Even there F1 does not follow: with XGBoost it rises only on NF-UNSW-NB15-v3.

The threshold-only baseline makes the same point from the other side. Section~\ref{sec:rq1-threshold} showed that on NF-UNSW-NB15-v3 it reproduces the gain of ROS on all four detectors without adding a flow or retraining. The values of $\alpha$ it selects on out-of-fold training predictions are mostly 0.25--0.75 on NF-UNSW-NB15-v3 and CIC-IDS2017 and 0--0.25 on CSE-CIC-IDS2018, and the full shift ($\alpha=1$) is harmful on every dataset. Reweighting therefore acts like a partial prior shift whose effective size is smaller than the nominal top-up ratio $T/n_c$; one plausible reason is that tree ensembles partly absorb the extra weight, for example through bootstrapping and leaf averaging in random forests. On CIC-IDS2017 the out-of-fold choice of $\alpha$ is too conservative for Web-XSS, and the threshold-only baseline falls short of reweighting; this is partly a limitation of choosing $\alpha$ on a few hundred training flows, but on this dataset PR-AUC also rises with the two boosted detectors (Fig.~\ref{fig:threshold}, bottom), so we cannot attribute the whole CIC-IDS2017 gain to the threshold.

\subsection{A controlled experiment: the test prior decides the sign}\label{sec:rq3-controlled}

\begin{figure*}[t]
  \centering
  \includegraphics[width=\textwidth]{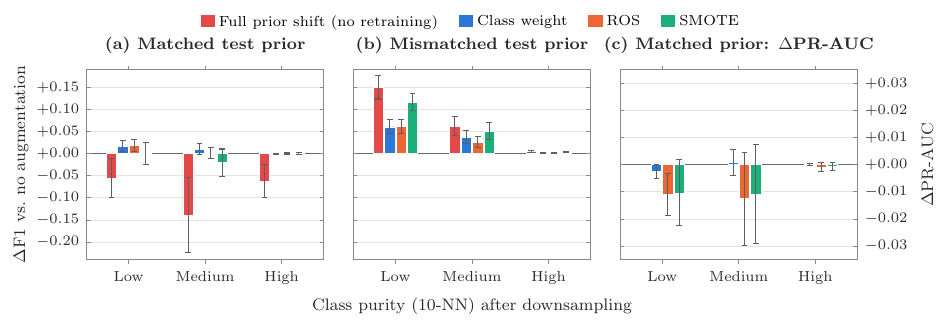}
  \caption{Controlled experiment: 18 well-represented attack classes (4, 5 and 9 from CSE-CIC-IDS2018, NF-UNSW-NB15-v3 and CIC-IDS2017) downsampled to $n \in \{10, 30, 100, 300\}$ training samples (2 detectors, 5 seeds; 144 class $\times$ $n$ $\times$ detector cells), grouped by the class's 10-NN purity after downsampling (low $<0.5$, medium $0.5$--$0.8$, high $>0.8$; 68, 22 and 54 cells). (a) Test prior matched to training (the test class is downsampled in the same proportion, averaged over 200 draws); (b) test set left unchanged, so the class is more frequent at test time than in training; (c) change in PR-AUC under the matched prior (full prior shift does not change the scores and is not drawn). Whiskers: 95\% confidence intervals across cells.}
  \label{fig:controlled}
\end{figure*}

The 13 real rare classes are too few, and too different in size and overlap, to separate the effect of sample size from that of overlap. We therefore built rare classes with known properties. For each of the 18 attack classes with at least 1,000 training flows (4 on CSE-CIC-IDS2018, 5 on NF-UNSW-NB15-v3 and 9 on CIC-IDS2017), we kept only $n \in \{10, 30, 100, 300\}$ randomly chosen training flows of that class, left all other classes unchanged, and compared no augmentation, class weighting, ROS and SMOTE (each topping the class up to 1,000) and the full prior shift ps, with SAORF and LightGBM and five seeds. We evaluated the same models in two ways. With a \emph{matched} prior, the class's test flows were subsampled in the same proportion as its training flows (200 draws), as in a stratified split and as for the real rare classes. With an \emph{unmatched} prior, the test set was left unchanged, so the class is much more frequent at test time than in training, as when an attack campaign makes a rare class common in deployment. The 144 class-size-detector cells are grouped by the class's 10-NN purity after downsampling (Fig.~\ref{fig:controlled}). The LLMs were not included, because each cell would require a new fine-tuning run.

With a matched prior (Fig.~\ref{fig:controlled}a) the experiment reproduces what we saw on the real rare classes. Separable classes (purity above 0.8, F1 0.98 without augmentation) gain nothing from any source (at most $\pm 0.001$). On overlapping classes (purity below 0.5, F1 0.22), class weighting and ROS gain about 0.02 and SMOTE nothing on average; on classes of medium purity, SMOTE loses 0.02. The full prior shift loses 0.05 to 0.14 in every group. No source raises PR-AUC in any group (Fig.~\ref{fig:controlled}c; largest change $+0.001$), so even the small gains of reweighting come from the threshold.

With an unmatched prior (Fig.~\ref{fig:controlled}b) the same models rank in reverse order. On overlapping classes, the full prior shift now gains 0.15, SMOTE 0.12, and class weighting and ROS 0.06; the more aggressively a method pushes predictions towards the rare class, the better it does, because the class really is more frequent at test time. Nothing about the models has changed, only the prior of the evaluation data. An augmentation gain measured on a test set whose attack prior differs from the training prior, as happens whenever attack classes are downsampled for training but not for testing, or when a test period contains an attack campaign, is therefore largely a statement about that prior, not about the augmentation. For deployment, the threshold, or equivalently the amount of reweighting, should be set for the attack prior expected in operation and the false-positive budget, not by topping classes up to a balanced count.

\subsection{Overlap is not an artefact of the compact features}\label{sec:rq3-features}

The overlap that limits every source could in principle be an artefact of our 10 compact features. Table~\ref{tab:fullpurity} repeats the purity analysis with all flow features exported for each dataset (73, 50 and 74 features). The full features remove most of the overlap with Benign: Web-XSS on CSE-CIC-IDS2018 rises from 0.82 to 0.94 and Web-BruteForce on CIC-IDS2017 from 0.55 to 0.72. The hardest classes, however, remain overlapping or become more so: Web-SQLi (0.32 to 0.23 on CSE-CIC-IDS2018, 0.07 to 0.06 on CIC-IDS2017), Backdoor (0.13 to 0.15), Analysis (0.32) and Infiltration on CIC-IDS2017 (0.36 to 0.23). What remains is mostly overlap between related attack classes: the web attacks with each other, and Backdoor, Analysis and Worms with Exploits and Fuzzers on NF-UNSW-NB15-v3. These classes are difficult to tell apart from a single flow, whatever features the exporter records.

\begin{table*}[t]
\centering
\caption{10-NN class purity of the real training flows of each rare class with the 10 compact features and with all exported flow features (73, 50 and 74 for CSE, NF and CIC), and the largest share of other-class neighbours with all features.}
\label{tab:fullpurity}
\small
\setlength{\tabcolsep}{4pt}
\begin{tabular}{@{}llrccl@{}}
\toprule
Data & Class & Train & 10 feat. & All feat. & Main other neighbour \\
\midrule
CSE & FTP-BruteForce & 29   & 0.87 & 1.00 & -- \\
    & Web-BruteForce & 101  & 0.91 & 0.94 & Infiltration (0.03) \\
    & Web-XSS        & 43   & 0.82 & 0.94 & Web-BruteForce (0.02) \\
    & Web-SQLi       & 16   & 0.32 & 0.23 & Web-BruteForce (0.57) \\
\midrule
NF  & Analysis       & 857  & 0.32 & 0.32 & Exploits (0.33) \\
    & Backdoor       & 2,204 & 0.13 & 0.15 & Exploits (0.34) \\
    & Shellcode      & 1,383 & 0.60 & 0.63 & Exploits (0.13) \\
    & Worms          & 99   & 0.27 & 0.44 & Exploits (0.34) \\
\midrule
CIC & Heartbleed     & 8    & 0.70 & 0.70 & Benign (0.30) \\
    & Infiltration   & 25   & 0.36 & 0.23 & Benign (0.66) \\
    & Web-BruteForce & 954  & 0.55 & 0.72 & Web-XSS (0.27) \\
    & Web-SQLi       & 11   & 0.07 & 0.06 & DoS GoldenEye (0.43) \\
    & Web-XSS        & 435  & 0.30 & 0.37 & Web-BruteForce (0.61) \\
\bottomrule
\end{tabular}
\end{table*}

\begin{figure*}[t]
  \centering
  \includegraphics[width=0.85\textwidth]{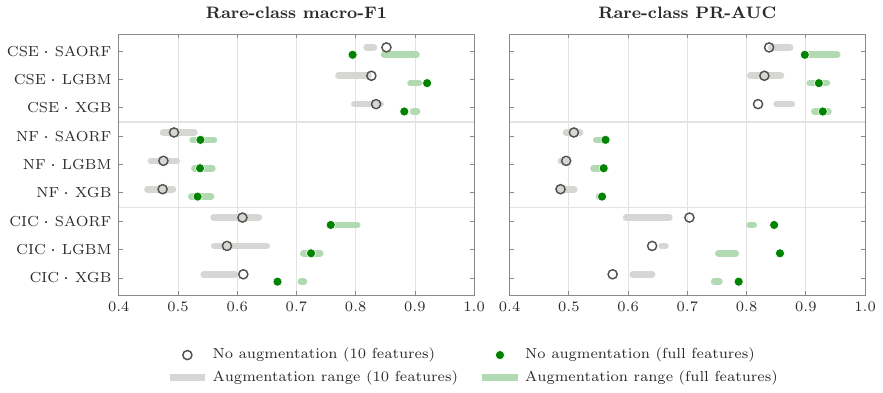}
  \caption{Compact (10) versus full flow features (73, 50 and 74 features for CSE-CIC-IDS2018, NF-UNSW-NB15-v3 and CIC-IDS2017), mean over 5 seeds on the original split. Circles: no augmentation; bars: range spanned by class weight, ROS and SMOTE in the same feature space. Moving to full features raises no-augmentation F1 by 0.045--0.149 in 8 of the 9 settings, more than any augmentation; the exception is SAORF on CSE-CIC-IDS2018, whose hyper-parameters were tuned on the 10-feature space.}
  \label{fig:features}
\end{figure*}

The full features nevertheless matter more than any augmentation. Fig.~\ref{fig:features} compares the detectors trained on both feature sets (five seeds, original split; the LLM sources exist only for the compact features). Moving to the full features raises rare-class macro-F1 without augmentation by 0.045 to 0.149 in eight of the nine dataset-detector settings, more than any augmentation achieves with the compact features (at most $+0.067$), and raises PR-AUC by 0.05 to 0.22. The exception is SAORF on CSE-CIC-IDS2018, whose hyper-parameters were tuned for 10 features and which drops by 0.057. With the full features, the relative behaviour of the sources is unchanged: reweighting gains around 0.02 on NF-UNSW-NB15-v3, and no augmentation keeps the highest or tied highest PR-AUC on NF-UNSW-NB15-v3 and CIC-IDS2017.

\subsection{External check on an industrial network}\label{sec:rq3-westermo}

To check that these conclusions are not specific to the CIC and UNSW families of datasets, we repeated the evaluation without the LLMs on the Westermo dataset~\citep{strandberg2023westermo}, captured on twelve hardware devices of an industrial network (\ref{app:westermo}). Its rare attack classes (SSH brute force, port scanning and man-in-the-middle) are almost separable in the compact features (purity 0.85--0.99). On them no source improves on no augmentation: the differences are at most 0.002 with the random forests and significantly negative ($-0.003$ to $-0.006$) with LightGBM and XGBoost, while benign false positives rise by 30--100\%. The threshold-only baseline, choosing $\alpha$ on training data alone, selects no shift in 30 of 40 runs. When the two port-scan labels, which differ only in the number of scanned devices, are kept separate, the single-device scan becomes a small overlapping class (purity 0.23). Only SAORF then benefits from reweighting (ROS $+0.020$), the threshold-only baseline gains more ($+0.030$), the gain comes at the expense of the neighbouring multi-device scan class, and PR-AUC falls. Here the overlap comes from the label definition rather than from missing features, and the conclusion is the same.

\subsection{Summary of findings}

The gains of augmentation and reweighting come from moving the decision boundary towards the rare classes, not from better discrimination. PR-AUC does not follow the F1 changes; a threshold change alone reproduces the gains where they are largest; and in a controlled experiment, the sign of the effect is set by whether the test prior matches the training prior. Separable classes have nothing to gain. Overlapping classes gain a little from a moderate shift, at the expense of neighbouring classes and benign traffic, and this overlap persists with the full flow features and on an industrial network. The most effective way to improve rare-attack detection in our experiments was better features, not more synthetic flows. Section~\ref{sec:guidance} turns these findings into a procedure.

\section{Practical guidance}\label{sec:guidance}

The results of Sections~\ref{sec:rq1}--\ref{sec:rq3} lead to two sets of recommendations: one for researchers who evaluate augmentation, or any other method aimed at rare attack classes, and one for operators who must decide what to do about a rare class in a deployed detector.

\subsection{An evaluation checklist for rare-attack methods}\label{sec:guidance-checklist}

Table~\ref{tab:checklist} lists the checks we consider necessary before a gain on rare attack classes is reported. Each check addresses an artefact that, in our experiments, was large enough to create or erase an apparent gain on its own. None of them requires more data or more compute than a typical evaluation already uses, except repeated splits, and those cost only training time.

\begin{table*}[t]
\centering
\caption{Checklist for evaluating methods aimed at rare attack classes. The last column points to the evidence in this paper.}
\label{tab:checklist}
\footnotesize
\setlength{\tabcolsep}{4pt}
\begin{tabular}{@{}>{\raggedright\arraybackslash}p{0.025\textwidth}>{\raggedright\arraybackslash}p{0.40\textwidth}>{\raggedright\arraybackslash}p{0.41\textwidth}>{\raggedright\arraybackslash}p{0.105\textwidth}@{}}
\toprule
 & Check & Why & Evidence \\
\midrule
1 & De-duplicate on the detector's features and remove vectors with conflicting labels before splitting; report per-class counts before and after. & Without it, 13--44\% of test flows were copies of training flows, one ``rare'' class became a common one, and up to a third of a class's flows carried conflicting labels. & Table~\ref{tab:dup} \\
2 & Split with zero exact train/test overlap; group flows recorded at several capture points. & Copies across the split reward memorisation by detectors and generators alike. & \S\ref{sec:rq1-dup}, \ref{app:westermo} \\
3 & Report the number of test flows per rare class and flag classes with fewer than about 20. & One flow in a 4-flow class moves its F1 by up to 0.17. & Table~\ref{tab:data} \\
4 & Use at least three, preferably five, repeated splits; report mean, standard deviation and wins across splits; retrain generators per split. & Split-to-split variability was 3--13 times seed-to-seed variability, and the two largest single-split LLM leads disappeared. & Fig.~\ref{fig:variance} \\
5 & Compare against class weighting and ROS with the same detector and hyper-parameters, not only against no augmentation. & No generator beat them consistently; most reported gains are within what they provide. & Table~\ref{tab:main} \\
6 & Include a threshold-only baseline whose shift is chosen on training data. & On one dataset it reproduced the full gain of oversampling without new data or retraining. & Fig.~\ref{fig:threshold} \\
7 & Report rare-class PR-AUC and benign false positives per 10,000 flows next to F1. & F1 changes were unrelated to PR-AUC changes, and every source raised false positives. & Tables~\ref{tab:apfp}, \ref{tab:dup} \\
8 & State the test attack prior relative to training; prefer a matched prior and evaluate a deployment prior separately. & The same models ranked in reverse order when the test prior was not matched. & Fig.~\ref{fig:controlled} \\
9 & Report per-class overlap, e.g.\ 10-NN class purity. & It separates classes with nothing to gain from classes where only the boundary can move. & Fig.~\ref{fig:perclass}, Table~\ref{tab:fullpurity} \\
10 & For generators, report fidelity (C2ST, memorisation) and TSTR against ROS; fix the augmentation size without test results. & High fidelity did not imply a detection gain; the amount added changed results by several hundredths. & Table~\ref{tab:fidelity}, \S\ref{sec:rq2-why} \\
11 & Fix the family of main comparisons before the analysis and correct within it. & With ten seeds the smallest Wilcoxon $p$ is 0.002; correcting over dozens of sources makes nothing significant, not correcting invites selection. & \S\ref{sec:metrics} \\
\bottomrule
\end{tabular}
\end{table*}

Items 4 to 6 matter most for the claims that are typical of augmentation papers. A gain over no augmentation on a single split, with significance over training seeds, is the result that each of our three artefacts could produce on its own. If a method still beats class weighting, ROS and a threshold-only baseline across repeated splits, and raises PR-AUC as well as F1, the gain is unlikely to be one of these artefacts. The code that implements the protocol, including de-duplication, repeated splits, the threshold-only baseline and the purity analysis, is available at \url{https://github.com/huihengli/prior-shift-ids}.

\subsection{A decision procedure for operators}\label{sec:guidance-deploy}

\begin{figure*}[t]
  \centering
  \includegraphics[width=0.72\textwidth]{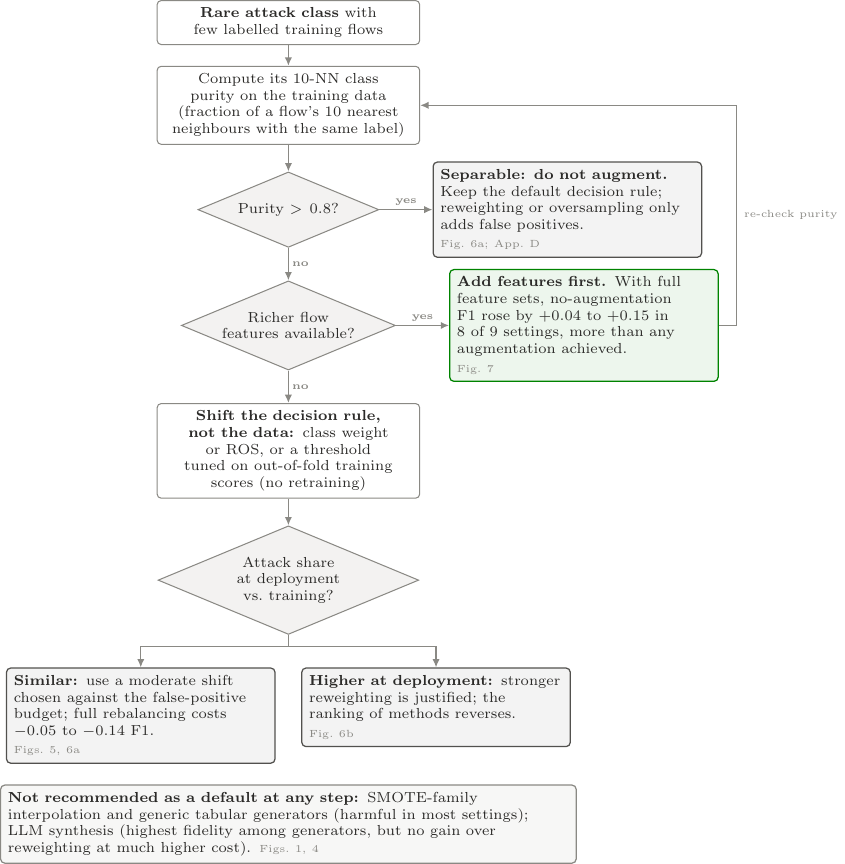}
  \caption{Practical decision procedure for a rare attack class, derived from the results in Figs.~\ref{fig:summary} and \ref{fig:perclass}--\ref{fig:features} and \ref{app:westermo}. Purity thresholds follow the grouping in Fig.~\ref{fig:controlled}; the effect sizes quoted in the boxes are those observed in this study and are not guaranteed to transfer to other datasets.}
  \label{fig:decision}
\end{figure*}

An operator facing a rare attack class with few labelled flows can follow the procedure in Fig.~\ref{fig:decision}. It requires only the training data and a small amount of computation, and its first step does not require training a detector at all.

\textbf{Measure overlap first.} The 10-NN class purity of the training flows of the class, computed in the feature space the detector will use, separates the cases. If the class is separable (purity above about 0.8), it is already detected well, and in our experiments no form of augmentation or reweighting improved it; on the separable classes of CSE-CIC-IDS2018, in the controlled experiment and on the industrial network, they left F1 unchanged or lower, and on the industrial network they raised benign false positives by 30--100\%. The default decision rule should be kept, and purity rechecked when new labelled flows arrive.

\textbf{If the class overlaps, improve the features before the data.} Moving from 10 to the full set of 50--74 exported flow features raised rare-class F1 without augmentation by 0.045 to 0.149 in eight of nine settings, more than any augmentation achieved. Features that describe payload, timing or session context are more likely to separate related attack classes than more flows described by the same features. Purity should be recomputed in the new feature space, since overlap with Benign often disappears while overlap between related attacks remains.

\textbf{If the overlap remains, move the decision rule, not the data.} Class weighting and ROS gave gains at least as large as any generator in our experiments, and a threshold shift on the existing model reproduced them on NF-UNSW-NB15-v3, at a fraction of the cost: a threshold shift needs no retraining, and its strength can be chosen on out-of-fold predictions of the training data. The strength should be set against the false-positive budget. Every shift towards a rare class also moves flows of neighbouring classes and of benign traffic into it, and rebalancing a class all the way to its nominal target lowered F1 by 0.05 to 0.14 in the controlled experiment.

\textbf{Set the shift for the deployment prior.} The right amount of shift depends on how frequent the attack is expected to be in operation relative to the training data. If the proportion is similar, a moderate shift is appropriate. If the attack is expected to be more common in operation, for example during a known campaign, a stronger shift is justified; in the controlled experiment the ranking of methods reversed under such a prior. Because the prior can change over time, the threshold is easier to maintain than a retrained, augmented model: it can be adjusted without new training data.

\textbf{Do not default to synthetic data.} Interpolation methods of the SMOTE family and generic tabular generators were harmful in most settings. Fine-tuned LLMs produced the most realistic synthetic flows, but they did not outperform reweighting, and producing them is far more expensive: fine-tuning and sampling took in the order of one GPU-hour on an NVIDIA A10 for each dataset and split, compared with seconds for oversampling or a threshold change. Synthetic flows may still serve purposes other than training a detector, such as testing a pipeline or sharing data without exposing real traffic, but those uses are outside the scope of this study.

\section{Discussion}\label{sec:discussion}

\subsection{Why realistic synthetic flows do not help the detector}\label{sec:disc-fidelity}

The central negative result of this study is that the most faithful generator we could build did not improve on reweighting. We think this follows from what the generator is asked to do. Our LLMs, like most generators used for augmentation, are conditioned on the real training flows of the rare class and trained to reproduce their distribution. When they succeed, as the C2ST values close to 0.5 show, their output carries essentially the information already contained in those flows. What the detector needs, however, is information about where the rare class ends and its neighbours begin, and that boundary is defined jointly by the rare class and every other class. Fidelity metrics, including ours, compare synthetic flows only with real flows of the same class and are therefore blind to it. Where a rare class is separable, the boundary is already clear and the detector needs nothing more. Where it overlaps with other classes, a faithful generator reproduces the overlap, and every synthetic flow placed in the overlap region adds weight to the rare class there, which is what reweighting does without the cost.

This view is consistent with results from imbalanced learning outside security. In a benchmark of tabular classifiers, balancing the training data improved the AUC of weaker models but not of XGBoost or CatBoost, and for label-based metrics such as F1, optimising the decision threshold gave prediction quality similar to balancing at lower cost~\citep{elor2022smote}. For logistic regression, random oversampling, undersampling and SMOTE did not improve discrimination and mainly inflated the predicted probabilities, at the expense of calibration~\citep{vandengoorbergh2022harm}. A classifier trained under one class prior can be adapted to another by adjusting its outputs, without retraining~\citep{saerens2002adjusting,menon2021longtail}. Our contribution is to show that the same holds for rare network attacks, for generators up to fine-tuned LLMs, and under an evaluation that removes the artefacts that otherwise make augmentation look effective.

The argument also says when generation could help: when the generator contributes information that the training flows do not contain. A language model has seen descriptions of attacks and protocols during pre-training, and LLM-driven synthesis of traffic from such knowledge rather than from captured flows has been proposed for IDS evaluation~\citep{kampourakis2026knowledge}; in principle, it could produce plausible variants of an attack that are absent from the training data. Our pipeline does not test this, because it conditions on real flows and evaluates on test flows drawn from the same distribution. Showing a benefit of this kind would require test data that contain variants absent from training, for example a later capture or a different network, and it would still have to beat reweighting and a threshold baseline on that data.

\subsection{Implications for research on augmentation and on LLMs for security}\label{sec:disc-implications}

The artefacts in Section~\ref{sec:rq1} are instances of known pitfalls of machine learning in security, such as data snooping, inappropriate baselines and inappropriate performance measures~\citep{arp2022dos,sommer2010outside}, and of known quality problems of the CIC datasets~\citep{engelen2021troubleshooting,liu2022error,lanvin2023errors}. What our results add is their size relative to the effects that augmentation studies report. Differences of a few hundredths in rare-class F1, typical of the gains attributed to new generators, are within the split-to-split standard deviation of two of our three datasets, are produced or removed by de-duplication, and can be obtained by moving a threshold. Variance across data splits is a recognised source of unreliable benchmark conclusions in machine learning in general~\citep{bouthillier2021variance}; for rare attack classes with a handful of test flows it dominates.

Two consequences follow. First, a new augmentation method for intrusion detection should be compared with class weighting, random oversampling and a threshold-only baseline on repeated splits, and its effect on PR-AUC and on benign false positives should be reported. The checklist in Table~\ref{tab:checklist} lists what we consider the minimum. Second, LLM-based generation of security data~\citep{przystupa2026llm,kampourakis2026knowledge}, and of tabular data more generally~\citep{seedat2024cllm,nakada2024synthetic}, should be evaluated by what it adds to a downstream task under such a protocol, not by fidelity alone. Our LLMs reached the best fidelity of all generators and still did not help, so fidelity cannot stand in for usefulness.

\subsection{Threats to validity}\label{sec:threats}

\textbf{Internal validity.} Detector hyper-parameters were tuned on the original split and reused on the repeated splits; this affects all sources equally and does not bias their comparison. CTGAN, TVAE and GReaT were run with default settings, and GReaT with a much smaller language model than our LLMs; they are not the basis of the main conclusion. The LLMs were fine-tuned again on only three of the five repeated splits, and the DPO/RPO feedback loop was run only for Qwen. The augmentation size was fixed per dataset; the one comparison of sizes we report was chosen after seeing test results and is used only to show the direction of the effect.

\textbf{Construct validity.} Removing feature vectors with conflicting labels makes every score refer to flows whose features determine their label; this is a deliberate choice, but it excludes flows that a deployed detector would encounter. Class purity depends on the feature space and on $k$; we use the same space as the detectors and report it for both compact and full features. Rare-class macro-F1 at the default decision rule depends on the threshold by construction; this is why we report PR-AUC and false positives next to it.

\textbf{External validity.} The three public datasets have known labelling and flow-construction problems~\citep{engelen2021troubleshooting,liu2022error,lanvin2023errors}, and we did not rerun our experiments on corrected versions; our de-duplication and conflict removal address some, but not all, of these problems. The LLMs generate only the ten compact features, and we did not evaluate LLM-generated flows with the full feature sets. Three observations suggest that the conclusion would not change, although only an experiment could confirm it. The compact space favours the generator, since both faithful generation and the verification of generated records become harder with 50 to 74 mutually dependent fields. The mechanism we identify does not depend on the feature space: a generator conditioned on the real flows of a class reproduces that class's overlap with its neighbours, and the hardest classes remain overlapping with the full features (Table~\ref{tab:fullpurity}). And for the sources that we could evaluate in both spaces, the relative behaviour of no augmentation, reweighting and SMOTE is the same (Section~\ref{sec:rq3-features}). We tested two 7--8B models from different families; their fidelity is already close to the limit of the two-sample test, so larger models are unlikely to change the role of overlap, but we did not test them. The controlled experiment does not include the LLMs. The industrial dataset comes from a single capture of about 90 minutes and has only one rare class that overlaps.

\textbf{Statistical conclusion validity.} Several rare classes have fewer than 20 test flows, and one has 3. We therefore base the main conclusions on repeated splits, report win counts rather than significance tests across three to five splits, and describe a source as consistently better only if it is better on every split. Tests over seeds on the original split are reported with the smallest attainable $p$-value in mind and corrected within a fixed family of main comparisons.

\section{Conclusion}\label{sec:conclusion}

Rare attack classes are where intrusion detectors fail most often and where synthetic data, recently from large language models, is most often proposed as a remedy. We have shown that the way such remedies are usually evaluated can manufacture their benefit. On three public flow datasets, duplicated and conflicting flows changed which classes were rare and how hard they were, single splits hid variability several times larger than the variability across seeds, and gains that looked like new information could be reproduced by moving a decision threshold.

Under an evaluation protocol that controls these artefacts, no generator, from SMOTE and generic tabular models to LLMs from two model families fine-tuned to produce flows that a classifier can barely distinguish from real ones, was consistently better than class weighting or random oversampling. Augmentation did not improve the ranking of rare-class flows and increased benign false positives. Where it helped, the help came from shifting the decision boundary, and a controlled experiment showed that whether such a shift helps or hurts depends on the attack prior of the test data. What limits rare-attack detection in these datasets is the overlap between classes in the feature space, which persists with all exported flow features and appears in an industrial network as well.

For researchers, we provide an evaluation protocol and an eleven-item checklist. For operators, we derive a simple procedure: measure class overlap, improve features before adding data, and set the decision threshold for the attack prior and the false-positive budget expected in operation, rather than generating synthetic flows by default.

Future work should test whether generators can contribute information that is absent from the training flows, for example attack variants evaluated on a later capture or a different network; whether the conclusions hold for richer feature sets and larger models; and how decision thresholds can be maintained as attack priors change during deployment.

\section*{Acknowledgements}
The authors acknowledge the use of the Batch Compute System in the Department of Computer Science at the University of Warwick, and associated support services, in the completion of this work.

Special thanks go to Guisheng Guo for proposing a part of the research direction, providing in-depth theoretical guidance on methodology and overall content, and conducting rigorous technical reviews. We are also deeply grateful to Professor Ligang He for his continuous academic guidance, critical manuscript revisions, and crucial assistance in securing computational resources. Additionally, we thank John Bower and Minghao Zhao for their valuable insights on the initial research framework, and Bin Ma for his professional advice on manuscript formatting and structural standardization.

\section*{Funding}
This research did not receive any specific grant from funding agencies in the public, commercial, or not-for-profit sectors.

\section*{Declaration of competing interest}
The authors declare that they have no known competing financial interests or personal relationships that could have appeared to influence the work reported in this paper.

\section*{Data availability}
The datasets used in this study are publicly available from their publishers (CSE-CIC-IDS2018, NF-UNSW-NB15-v3, CIC-IDS2017 and the Westermo network traffic dataset). The code, configuration and result files are available at \url{https://github.com/huihengli/prior-shift-ids}.

\section*{Declaration of generative AI and AI-assisted technologies in the writing process}
During the preparation of this work the authors used Claude AI in order to enhance the language precision and readability. After using this tool, the authors reviewed and edited the content as needed and take full responsibility for the content of the publication.

\FloatBarrier
\appendix
\renewcommand{\thetable}{\thesection.\arabic{table}}
\renewcommand{\thefigure}{\thesection.\arabic{figure}}

\section{Complete results}\label{app:results}
\setcounter{table}{0}\setcounter{figure}{0}

Tables~\ref{tab:appA-cse}--\ref{tab:appA-cic} report every source on the original split with all four detectors (10 seeds). The LLM rows include the untuned (few-shot) model, the three overlap-filter variants of the fine-tuned model (Section~\ref{sec:sources}) and, for Qwen on CSE-CIC-IDS2018, the third round of the DPO/RPO feedback loop. Table~\ref{tab:appA-resplit} reports the sources that were run on all five repeated splits; the LLM sources were run on the first three (Table~\ref{tab:main}).

\begin{table*}[!t]
\centering
\caption{CSE-CIC-IDS2018, original split: rare-class macro-F1 per detector (mean over 10 seeds), and rare-class PR-AUC and benign false positives per 10,000 flows averaged over the four detectors. $^{+}$/$^{-}$: higher/lower than no augmentation, Wilcoxon signed-rank $p<0.05$ over seeds (uncorrected). PR-AUC is not given for ps and cvps, which leave the scores unchanged.}
\label{tab:appA-cse}
\footnotesize
\setlength{\tabcolsep}{3pt}
\begin{tabular}{@{}lcccccc@{}}
\toprule
Source & SAORF & RF-grid & LGBM & XGB & PR-AUC & FP/10k \\
\midrule
\multicolumn{7}{@{}l}{\emph{Baselines and reweighting}}\\
\quad None & 0.853 & 0.821 & 0.826 & 0.837 & 0.826 & 0.68 \\
\quad Class weight & 0.832$^{-}$ & 0.795$^{-}$ & 0.785$^{-}$ & 0.802$^{-}$ & 0.832 & 1.32 \\
\quad ROS & 0.824$^{-}$ & 0.784$^{-}$ & 0.780$^{-}$ & 0.831 & 0.824 & 1.44 \\
\quad Full prior shift (ps) & 0.654$^{-}$ & 0.715$^{-}$ & 0.768$^{-}$ & 0.765$^{-}$ & -- & 6.15 \\
\quad Threshold only (cvps) & 0.822$^{-}$ & 0.816 & 0.800$^{-}$ & 0.827$^{-}$ & -- & 0.93 \\
\midrule
\multicolumn{7}{@{}l}{\emph{Interpolation and generic generators}}\\
\quad SMOTE & 0.841$^{-}$ & 0.806$^{-}$ & 0.824 & 0.821$^{-}$ & 0.870 & 1.55 \\
\quad Borderline-SMOTE & 0.784$^{-}$ & 0.766$^{-}$ & 0.801$^{-}$ & 0.821$^{-}$ & 0.815 & 2.00 \\
\quad ADASYN & 0.791$^{-}$ & 0.736$^{-}$ & 0.803$^{-}$ & 0.791$^{-}$ & 0.837 & 3.18 \\
\quad CTGAN & 0.769$^{-}$ & 0.735$^{-}$ & 0.734$^{-}$ & 0.706$^{-}$ & 0.760 & 3.15 \\
\quad TVAE & 0.709$^{-}$ & 0.646$^{-}$ & 0.673$^{-}$ & 0.653$^{-}$ & 0.795 & 4.56 \\
\quad GReaT & 0.787$^{-}$ & 0.701$^{-}$ & 0.690$^{-}$ & 0.794$^{-}$ & 0.806 & 1.03 \\
\midrule
\multicolumn{7}{@{}l}{\emph{LLM (Qwen2.5-7B-Instruct)}}\\
\quad Qwen, no FT & 0.786$^{-}$ & 0.782$^{-}$ & 0.743$^{-}$ & 0.755$^{-}$ & 0.835 & 2.37 \\
\quad Qwen, no overlap filter & 0.777$^{-}$ & 0.751$^{-}$ & 0.752$^{-}$ & 0.758$^{-}$ & 0.824 & 2.88 \\
\quad Qwen, uniform $\tau=0.5$ & 0.837$^{-}$ & 0.791$^{-}$ & 0.811$^{-}$ & 0.842$^{+}$ & 0.844 & 1.33 \\
\quad Qwen, per-class $\tau_c$ & 0.772$^{-}$ & 0.773$^{-}$ & 0.762$^{-}$ & 0.751$^{-}$ & 0.818 & 2.45 \\
\quad Qwen, DPO/RPO round 3, $\tau=0.5$ & 0.812$^{-}$ & 0.793$^{-}$ & 0.818$^{-}$ & 0.829$^{-}$ & 0.839 & 1.43 \\
\midrule
\multicolumn{7}{@{}l}{\emph{LLM (Llama-3.1-8B-Instruct)}}\\
\quad Llama, no FT & 0.795$^{-}$ & 0.747$^{-}$ & 0.750$^{-}$ & 0.767$^{-}$ & 0.832 & 1.88 \\
\quad Llama, no overlap filter & 0.811$^{-}$ & 0.772$^{-}$ & 0.791$^{-}$ & 0.753$^{-}$ & 0.847 & 2.00 \\
\quad Llama, uniform $\tau=0.5$ & 0.829$^{-}$ & 0.792$^{-}$ & 0.824 & 0.787$^{-}$ & 0.842 & 1.57 \\
\quad Llama, per-class $\tau_c$ & 0.808$^{-}$ & 0.780$^{-}$ & 0.785$^{-}$ & 0.771$^{-}$ & 0.853 & 1.71 \\
\bottomrule
\end{tabular}
\end{table*}

\begin{table*}[!t]
\centering
\caption{NF-UNSW-NB15-v3, original split: rare-class macro-F1 per detector (mean over 10 seeds), and rare-class PR-AUC and benign false positives per 10,000 flows averaged over the four detectors. $^{+}$/$^{-}$: higher/lower than no augmentation, Wilcoxon signed-rank $p<0.05$ over seeds (uncorrected). PR-AUC is not given for ps and cvps, which leave the scores unchanged.}
\label{tab:appA-nf}
\footnotesize
\setlength{\tabcolsep}{3pt}
\begin{tabular}{@{}lcccccc@{}}
\toprule
Source & SAORF & RF-grid & LGBM & XGB & PR-AUC & FP/10k \\
\midrule
\multicolumn{7}{@{}l}{\emph{Baselines and reweighting}}\\
\quad None & 0.493 & 0.486 & 0.475 & 0.470 & 0.498 & 1.85 \\
\quad Class weight & 0.525$^{+}$ & 0.488 & 0.497$^{+}$ & 0.483$^{+}$ & 0.501 & 2.18 \\
\quad ROS & 0.527$^{+}$ & 0.516$^{+}$ & 0.508$^{+}$ & 0.489$^{+}$ & 0.500 & 2.21 \\
\quad Full prior shift (ps) & 0.412$^{-}$ & 0.410$^{-}$ & 0.492$^{+}$ & 0.449$^{-}$ & -- & 3.37 \\
\quad Threshold only (cvps) & 0.526$^{+}$ & 0.513$^{+}$ & 0.499$^{+}$ & 0.480$^{+}$ & -- & 2.12 \\
\midrule
\multicolumn{7}{@{}l}{\emph{Interpolation and generic generators}}\\
\quad SMOTE & 0.479$^{-}$ & 0.467$^{-}$ & 0.456$^{-}$ & 0.448$^{-}$ & 0.491 & 2.68 \\
\quad Borderline-SMOTE & 0.497$^{+}$ & 0.492$^{+}$ & 0.489$^{+}$ & 0.477$^{+}$ & 0.480 & 2.50 \\
\quad ADASYN & 0.453$^{-}$ & 0.440$^{-}$ & 0.446$^{-}$ & 0.429$^{-}$ & 0.494 & 2.81 \\
\quad CTGAN & 0.468$^{-}$ & 0.445$^{-}$ & 0.466$^{-}$ & 0.469 & 0.462 & 6.24 \\
\quad TVAE & 0.448$^{-}$ & 0.435$^{-}$ & 0.442$^{-}$ & 0.433$^{-}$ & 0.436 & 6.82 \\
\quad GReaT & 0.433$^{-}$ & 0.421$^{-}$ & 0.426$^{-}$ & 0.418$^{-}$ & 0.413 & 6.61 \\
\midrule
\multicolumn{7}{@{}l}{\emph{LLM (Qwen2.5-7B-Instruct)}}\\
\quad Qwen, no FT & 0.490 & 0.483$^{-}$ & 0.474$^{-}$ & 0.486$^{+}$ & 0.501 & 3.17 \\
\quad Qwen, no overlap filter & 0.497$^{+}$ & 0.495$^{+}$ & 0.486$^{+}$ & 0.483$^{+}$ & 0.479 & 2.55 \\
\quad Qwen, uniform $\tau=0.5$ & 0.474$^{-}$ & 0.474$^{-}$ & 0.477 & 0.468 & 0.462 & 2.67 \\
\quad Qwen, per-class $\tau_c$ & 0.498$^{+}$ & 0.493$^{+}$ & 0.489$^{+}$ & 0.491$^{+}$ & 0.475 & 2.74 \\
\midrule
\multicolumn{7}{@{}l}{\emph{LLM (Llama-3.1-8B-Instruct)}}\\
\quad Llama, no FT & 0.489 & 0.486 & 0.467$^{-}$ & 0.477$^{+}$ & 0.493 & 3.47 \\
\quad Llama, no overlap filter & 0.500$^{+}$ & 0.496$^{+}$ & 0.500$^{+}$ & 0.482$^{+}$ & 0.482 & 2.46 \\
\quad Llama, uniform $\tau=0.5$ & 0.478$^{-}$ & 0.469$^{-}$ & 0.472 & 0.474$^{+}$ & 0.462 & 2.49 \\
\quad Llama, per-class $\tau_c$ & 0.498$^{+}$ & 0.499$^{+}$ & 0.499$^{+}$ & 0.493$^{+}$ & 0.483 & 2.50 \\
\bottomrule
\end{tabular}
\end{table*}

\begin{table*}[!t]
\centering
\caption{CIC-IDS2017, original split: rare-class macro-F1 per detector (mean over 10 seeds), and rare-class PR-AUC and benign false positives per 10,000 flows averaged over the four detectors. $^{+}$/$^{-}$: higher/lower than no augmentation, Wilcoxon signed-rank $p<0.05$ over seeds (uncorrected). PR-AUC is not given for ps and cvps, which leave the scores unchanged.}
\label{tab:appA-cic}
\footnotesize
\setlength{\tabcolsep}{3pt}
\begin{tabular}{@{}lcccccc@{}}
\toprule
Source & SAORF & RF-grid & LGBM & XGB & PR-AUC & FP/10k \\
\midrule
\multicolumn{7}{@{}l}{\emph{Baselines and reweighting}}\\
\quad None & 0.610 & 0.687 & 0.583 & 0.611 & 0.654 & 73.00 \\
\quad Class weight & 0.634$^{+}$ & 0.710$^{+}$ & 0.595$^{+}$ & 0.593$^{-}$ & 0.657 & 74.87 \\
\quad ROS & 0.634$^{+}$ & 0.671 & 0.634$^{+}$ & 0.600$^{-}$ & 0.653 & 74.36 \\
\quad Full prior shift (ps) & 0.261$^{-}$ & 0.310$^{-}$ & 0.530$^{-}$ & 0.453$^{-}$ & -- & 90.11 \\
\quad Threshold only (cvps) & 0.606 & 0.661 & 0.567 & 0.583$^{-}$ & -- & 74.24 \\
\midrule
\multicolumn{7}{@{}l}{\emph{Interpolation and generic generators}}\\
\quad SMOTE & 0.547$^{-}$ & 0.557$^{-}$ & 0.541$^{-}$ & 0.527$^{-}$ & 0.622 & 77.88 \\
\quad Borderline-SMOTE & 0.619 & 0.583$^{-}$ & 0.632$^{+}$ & 0.617 & 0.645 & 76.20 \\
\quad ADASYN & 0.530$^{-}$ & 0.558$^{-}$ & 0.539$^{-}$ & 0.558$^{-}$ & 0.629 & 78.76 \\
\quad CTGAN & 0.396$^{-}$ & 0.367$^{-}$ & 0.422$^{-}$ & 0.466$^{-}$ & 0.515 & 85.76 \\
\quad TVAE & 0.402$^{-}$ & 0.343$^{-}$ & 0.397$^{-}$ & 0.434$^{-}$ & 0.506 & 88.27 \\
\quad GReaT & 0.494$^{-}$ & 0.487$^{-}$ & 0.510$^{-}$ & 0.477$^{-}$ & 0.610 & 74.51 \\
\midrule
\multicolumn{7}{@{}l}{\emph{LLM (Qwen2.5-7B-Instruct)}}\\
\quad Qwen, no FT & 0.616$^{+}$ & 0.679 & 0.592$^{+}$ & 0.625$^{+}$ & 0.645 & 73.22 \\
\quad Qwen, no overlap filter & 0.611 & 0.619$^{-}$ & 0.646$^{+}$ & 0.600 & 0.626 & 76.74 \\
\quad Qwen, uniform $\tau=0.5$ & 0.630$^{+}$ & 0.694$^{+}$ & 0.612$^{+}$ & 0.599$^{-}$ & 0.650 & 72.77 \\
\quad Qwen, per-class $\tau_c$ & 0.611 & 0.626$^{-}$ & 0.651$^{+}$ & 0.620 & 0.633 & 76.73 \\
\midrule
\multicolumn{7}{@{}l}{\emph{LLM (Llama-3.1-8B-Instruct)}}\\
\quad Llama, no FT & 0.559$^{-}$ & 0.580$^{-}$ & 0.570$^{-}$ & 0.566$^{-}$ & 0.629 & 74.00 \\
\quad Llama, no overlap filter & 0.602$^{-}$ & 0.628$^{-}$ & 0.621$^{+}$ & 0.589$^{-}$ & 0.623 & 76.56 \\
\quad Llama, uniform $\tau=0.5$ & 0.631$^{+}$ & 0.693 & 0.696$^{+}$ & 0.591$^{-}$ & 0.652 & 73.78 \\
\quad Llama, per-class $\tau_c$ & 0.602$^{-}$ & 0.630$^{-}$ & 0.626$^{+}$ & 0.591$^{-}$ & 0.625 & 77.03 \\
\bottomrule
\end{tabular}
\end{table*}

\begin{table*}[!t]
\centering
\caption{Rare-class macro-F1 on all five repeated splits (each split averaged over five seeds; mean $\pm$ standard deviation across splits) and number of splits on which each source is above no augmentation.}
\label{tab:appA-resplit}
\footnotesize
\setlength{\tabcolsep}{3pt}
\begin{tabular}{@{}llccccccc@{}}
\toprule
 & & \multicolumn{4}{c}{Rare-class macro-F1} & \multicolumn{3}{c}{Wins vs none (of 5)} \\
\cmidrule(lr){3-6}\cmidrule(l){7-9}
Data & Detector & None & CW & ROS & SMOTE & CW & ROS & SMOTE \\
\midrule
CSE & SAORF & 0.846{\scriptsize\,$\pm$.037} & 0.841{\scriptsize\,$\pm$.048} & 0.822{\scriptsize\,$\pm$.052} & 0.795{\scriptsize\,$\pm$.041} & 1 & 1 & 0 \\
 & RF-grid & 0.822{\scriptsize\,$\pm$.034} & 0.822{\scriptsize\,$\pm$.050} & 0.785{\scriptsize\,$\pm$.039} & 0.757{\scriptsize\,$\pm$.031} & 3 & 0 & 0 \\
 & LightGBM & 0.792{\scriptsize\,$\pm$.025} & 0.758{\scriptsize\,$\pm$.048} & 0.813{\scriptsize\,$\pm$.042} & 0.791{\scriptsize\,$\pm$.038} & 0 & 4 & 3 \\
 & XGBoost & 0.822{\scriptsize\,$\pm$.027} & 0.803{\scriptsize\,$\pm$.066} & 0.811{\scriptsize\,$\pm$.061} & 0.798{\scriptsize\,$\pm$.029} & 3 & 3 & 2 \\
\midrule
NF & SAORF & 0.473{\scriptsize\,$\pm$.010} & 0.509{\scriptsize\,$\pm$.010} & 0.510{\scriptsize\,$\pm$.006} & 0.460{\scriptsize\,$\pm$.008} & 5 & 5 & 0 \\
 & RF-grid & 0.471{\scriptsize\,$\pm$.009} & 0.484{\scriptsize\,$\pm$.011} & 0.503{\scriptsize\,$\pm$.009} & 0.455{\scriptsize\,$\pm$.011} & 4 & 5 & 0 \\
 & LightGBM & 0.458{\scriptsize\,$\pm$.019} & 0.471{\scriptsize\,$\pm$.017} & 0.476{\scriptsize\,$\pm$.011} & 0.437{\scriptsize\,$\pm$.009} & 5 & 5 & 1 \\
 & XGBoost & 0.456{\scriptsize\,$\pm$.013} & 0.477{\scriptsize\,$\pm$.009} & 0.474{\scriptsize\,$\pm$.004} & 0.436{\scriptsize\,$\pm$.005} & 4 & 5 & 0 \\
\midrule
CIC & SAORF & 0.637{\scriptsize\,$\pm$.045} & 0.655{\scriptsize\,$\pm$.051} & 0.664{\scriptsize\,$\pm$.045} & 0.609{\scriptsize\,$\pm$.004} & 5 & 4 & 2 \\
 & RF-grid & 0.590{\scriptsize\,$\pm$.024} & 0.625{\scriptsize\,$\pm$.036} & 0.599{\scriptsize\,$\pm$.039} & 0.533{\scriptsize\,$\pm$.020} & 5 & 4 & 0 \\
 & LightGBM & 0.603{\scriptsize\,$\pm$.049} & 0.668{\scriptsize\,$\pm$.041} & 0.669{\scriptsize\,$\pm$.030} & 0.607{\scriptsize\,$\pm$.015} & 5 & 5 & 3 \\
 & XGBoost & 0.608{\scriptsize\,$\pm$.039} & 0.670{\scriptsize\,$\pm$.028} & 0.668{\scriptsize\,$\pm$.028} & 0.590{\scriptsize\,$\pm$.020} & 5 & 5 & 2 \\
\bottomrule
\end{tabular}
\end{table*}

\clearpage
\section{Detectors and hyper-parameter tuning}\label{app:detectors}
\setcounter{table}{0}\setcounter{figure}{0}

Before fixing the detectors we compared five tuning methods for the random forest under the same budget: 40 evaluations of 3-fold stratified cross-validated macro-F1 on a subsample of at most 30,000 training flows, repeated for three seeds, over the search space given in Section~\ref{sec:detectors}. Table~\ref{tab:appB-tuners} shows that simulated annealing is not the best method on any dataset; the differences between the best four methods are within about 0.01 on CSE-CIC-IDS2018 and NF-UNSW-NB15-v3. We keep SAORF because it is the strongest random-forest configuration on the test set of CSE-CIC-IDS2018 and RF-grid as a second, independently tuned random forest; we make no claim about simulated annealing as a tuning method. Table~\ref{tab:appB-params} lists the selected hyper-parameters and Table~\ref{tab:appB-detectors} the test-set performance and cost of the candidate detectors without augmentation. LightGBM and XGBoost are deterministic in our setting, so their standard deviation across seeds is zero. LightGBM's default settings diverged numerically on the smallest classes of CSE-CIC-IDS2018 (rare-class macro-F1 0.23), which is why we use the regularised configuration given in Section~\ref{sec:detectors}.

\begin{table*}[!t]
\centering
\caption{Best cross-validated macro-F1 (mean $\pm$ standard deviation over three seeds) of five tuning methods for the random forest with the same budget of 40 evaluations.}
\label{tab:appB-tuners}
\small
\begin{tabular}{@{}lccc@{}}
\toprule
Method & CSE-CIC-IDS2018 & NF-UNSW-NB15-v3 & CIC-IDS2017 \\
\midrule
Optuna (TPE)        & \textbf{0.909} $\pm$ 0.009 & \textbf{0.667} $\pm$ 0.002 & 0.885 $\pm$ 0.018 \\
Genetic algorithm   & 0.908 $\pm$ 0.012 & 0.666 $\pm$ 0.001 & 0.884 $\pm$ 0.010 \\
Random search       & 0.902 $\pm$ 0.011 & 0.665 $\pm$ 0.003 & 0.883 $\pm$ 0.010 \\
Simulated annealing & 0.901 $\pm$ 0.012 & 0.663 $\pm$ 0.002 & 0.872 $\pm$ 0.022 \\
Grid search         & 0.897 $\pm$ 0.013 & 0.657 $\pm$ 0.001 & \textbf{0.887} $\pm$ 0.002 \\
\bottomrule
\end{tabular}
\end{table*}

\begin{table*}[!t]
\centering
\caption{Selected random-forest hyper-parameters (best of three tuning seeds).}
\label{tab:appB-params}
\small
\setlength{\tabcolsep}{4pt}
\begin{tabular}{@{}llccccc@{}}
\toprule
Data & Detector & Trees & Max.\ depth & Min.\ split & Min.\ leaf & Max.\ features \\
\midrule
CSE & SAORF   & 377 & 20 & 6  & 1 & 0.78 \\
    & RF-grid & 400 & 40 & 2  & 1 & 1.00 \\
NF  & SAORF   & 168 & 25 & 11 & 3 & 0.57 \\
    & RF-grid & 400 & 40 & 20 & 1 & 1.00 \\
CIC & SAORF   & 305 & 26 & 7  & 1 & 0.60 \\
    & RF-grid & 400 & 40 & 2  & 1 & 1.00 \\
\bottomrule
\end{tabular}
\end{table*}

\begin{table*}[!t]
\centering
\caption{Candidate detectors without augmentation on the original test set (10 seeds): rare-class macro-F1 (mean $\pm$ standard deviation), and model size. Training times are 20--40\,s for SAORF, 67--88\,s for RF-grid and 7--20\,s for LightGBM and XGBoost. RF-default: scikit-learn defaults; RF-Optuna/GA/random: random forests tuned with the corresponding method; MLP: multilayer perceptron.}
\label{tab:appB-detectors}
\footnotesize
\setlength{\tabcolsep}{4pt}
\begin{tabular}{@{}lcccccc@{}}
\toprule
 & \multicolumn{2}{c}{CSE-CIC-IDS2018} & \multicolumn{2}{c}{NF-UNSW-NB15-v3} & \multicolumn{2}{c}{CIC-IDS2017} \\
\cmidrule(lr){2-3}\cmidrule(lr){4-5}\cmidrule(l){6-7}
Detector & Rare F1 & Size (MB) & Rare F1 & Size (MB) & Rare F1 & Size (MB) \\
\midrule
SAORF & \textbf{0.852}{\scriptsize\,$\pm$.003} & 280.1 & 0.493{\scriptsize\,$\pm$.004} & 166.0 & 0.609{\scriptsize\,$\pm$.005} & 84.6 \\
RF-grid & 0.822{\scriptsize\,$\pm$.007} & 841.2 & 0.486{\scriptsize\,$\pm$.004} & 340.1 & \textbf{0.687}{\scriptsize\,$\pm$.014} & 182.6 \\
LightGBM & 0.826{\scriptsize\,$\pm$.000} & 6.5 & 0.475{\scriptsize\,$\pm$.000} & 19.4 & 0.583{\scriptsize\,$\pm$.000} & 18.0 \\
XGBoost & 0.851{\scriptsize\,$\pm$.000} & 6.4 & 0.480{\scriptsize\,$\pm$.000} & 15.5 & 0.662{\scriptsize\,$\pm$.000} & 7.6 \\
RF-default & 0.817{\scriptsize\,$\pm$.007} & 256.2 & 0.494{\scriptsize\,$\pm$.006} & 339.6 & 0.611{\scriptsize\,$\pm$.012} & 55.4 \\
RF-Optuna & 0.849{\scriptsize\,$\pm$.007} & 35.3 & 0.501{\scriptsize\,$\pm$.002} & 148.4 & 0.637{\scriptsize\,$\pm$.023} & 38.8 \\
RF-GA & 0.849{\scriptsize\,$\pm$.007} & 297.2 & 0.505{\scriptsize\,$\pm$.003} & 200.1 & 0.620{\scriptsize\,$\pm$.034} & 72.3 \\
RF-random & 0.807{\scriptsize\,$\pm$.019} & 74.3 & \textbf{0.508}{\scriptsize\,$\pm$.003} & 403.3 & 0.605{\scriptsize\,$\pm$.008} & 40.8 \\
MLP & 0.537{\scriptsize\,$\pm$.064} & 0.3 & 0.245{\scriptsize\,$\pm$.037} & 0.3 & 0.173{\scriptsize\,$\pm$.109} & 0.3 \\
\bottomrule
\end{tabular}
\end{table*}

\clearpage
\section{LLM pipeline details}\label{app:llm}
\setcounter{table}{0}\setcounter{figure}{0}

\subsection{Prompt}

All fine-tuning examples, generation prompts and preference pairs use the same chat format. The system message is:

\begin{quote}\small\ttfamily\raggedright
You are a network traffic simulator for intrusion-detection research. You output exactly one realistic bidirectional flow record as a single-line JSON object and nothing else.
\end{quote}

\noindent The user message is:

\begin{quote}\small\ttfamily\raggedright
Traffic class: \textit{<label>} --- \textit{<one-line description>}.\\
Fields: dst\_port: destination port (0-65535); protocol: IANA protocol number (6=TCP, 17=UDP, 1=ICMP, 0=HOPOPT); flow\_duration: flow duration in microseconds; fwd\_pkts / bwd\_pkts: number of packets in forward / backward direction; fwd\_bytes / bwd\_bytes: total payload bytes in forward / backward direction (average payload per packet cannot exceed 65535; a flow has at least one packet).\\
Real examples of this class:\\
\textit{<three JSON records>}\\
Generate ONE new, different but realistic \textit{<label>} flow. Do not copy an example. Output only JSON with exactly the keys [dst\_port, protocol, flow\_duration, fwd\_pkts, bwd\_pkts, fwd\_bytes, bwd\_bytes].
\end{quote}

\noindent The class descriptions are short factual statements, for example ``SQL injection requests against a web application over HTTP'' for Web-SQLi and ``traffic of a backdoor that bypasses authentication to give remote access'' for Backdoor. The output is parsed as the first JSON object in the response; keys are matched case-insensitively and values converted to numbers. Generation is limited to 256 new tokens.

\subsection{Development of the pipeline}\label{app:llm-dev}

The configuration in Section~\ref{sec:sources} is the result of several failed configurations on CSE-CIC-IDS2018, which we report because they show where a straightforward LLM pipeline goes wrong.

\textbf{Memorisation.} In the first configuration, every real flow of a rare class served as a fine-tuning target 20 times, for three epochs. Validation loss fell to 0.18 (about 1.1 before fine-tuning), and 92\% of the generated flows were near-copies of training flows; the share of distinct outputs fell from 72\% to 7\%. Limiting each rare flow to two targets and one epoch removed the collapse (distinct outputs 70\%, no near-copies after filtering).

\textbf{Mode loss.} With three examples drawn at random from the class, the untuned model never generated the short Web-XSS flows (a few packets), which make up a third of the training flows and most of the test flows, and it generated Web-BruteForce flows with a median of 78 forward packets, between the two real modes of about 5 and 153. Anchor prompts with anchor-balanced acceptance, together with fine-tuning, restored the modal proportions (Table~\ref{tab:appC-modes}). Anchor prompts alone did not: the untuned model still produced no short Web-XSS flows.

\textbf{Preference optimisation.} DPO with LoRA and learning rate $5\times10^{-6}$ did not learn (loss constant at $\ln 2$, reward margin about 0.005). At $5\times10^{-5}$ without a likelihood term, the model collapsed in the second round: the average log-probability of the chosen responses fell from $-12$ to $-61$, 88\% of the outputs were no longer valid JSON, and the parseable outputs drifted to one-packet flows on ports 22 and 23, which the detector misclassified and the hardness term therefore rewarded. Adding the RPO likelihood term ($\alpha=1$), lowering the learning rate to $2\times10^{-5}$ and stopping the loop if fewer than 90\% of the outputs parse prevented the collapse; the loop then barely changed the model (Section~\ref{sec:rq2-why}).

\textbf{Hardness reward.} In the version of the reward used for these runs, $R_{\mathrm{hard}}$ was not multiplied by $R_{\mathrm{fid}}$ and no overlap filter was applied during generation. Fine-tuned samples then raised the number of false Web-SQLi alarms of SAORF from 1 to 20 on one seed while detecting one additional test flow, and the first feedback round distorted the modal proportions again (Table~\ref{tab:appC-modes}). This motivated the multiplicative coupling, the overlap filter and the hard gate in the final reward.

\begin{table*}[!t]
\centering
\caption{Share of short flows (at most five forward packets) among real training flows and accepted synthetic flows, CSE-CIC-IDS2018, original split, Qwen.}
\label{tab:appC-modes}
\small
\begin{tabular}{@{}lccc@{}}
\toprule
Source & Web-BruteForce & Web-SQLi & Web-XSS \\
\midrule
Real training flows                    & 0.48 & 0.81 & 0.33 \\
Untuned, random examples               & --   & 0.54 & 0.00 \\
Untuned, anchor prompts                & 0.33 & 0.62 & 0.00 \\
Fine-tuned, anchor prompts             & 0.45 & 0.79 & 0.23 \\
Fine-tuned, after one feedback round   & 0.18 & 0.71 & 0.41 \\
\bottomrule
\end{tabular}
\end{table*}

\subsection{Generation and filtering statistics}

Table~\ref{tab:appC-gen} summarises generation on the three repeated splits on which both models were fine-tuned. After fine-tuning, every output of both models was valid JSON. On CSE-CIC-IDS2018, where the rare classes have the fewest flows (16 to 101), the share of distinct outputs is lowest and the share of near-copies flagged by $P_{\mathrm{mem}}$ is highest; these are removed by the filter. Llama accepts more candidates than Qwen on CIC-IDS2017 (30--34\% versus 17--19\%); otherwise the two models behave almost identically. The number of accepted Web-SQLi flows on CIC-IDS2017 varies strongly between splits (for Qwen 37, 461 and 139), because its real flows have a purity close to zero and the acceptance of a candidate depends on which few flows are in the training set.

\begin{table}[!htbp]
\centering
\caption{Generation statistics of the fine-tuned models on repeated splits r1--r3 (range over splits) and of the untuned models on the original split. Valid: outputs that parse and satisfy the physical constraints. Distinct: share of distinct valid outputs. Near-copy: share of valid outputs flagged by $P_{\mathrm{mem}}$. Accepted: accepted candidates per generated candidate (uniform overlap filter). The untuned Qwen run on CSE-CIC-IDS2018 used an earlier version of the pipeline and is omitted.}
\label{tab:appC-gen}
\footnotesize
\setlength{\tabcolsep}{3.5pt}
\begin{tabular}{@{}llcccc@{}}
\toprule
Data & Model & Valid & Distinct & Near-copy & Accepted \\
\midrule
CSE & Qwen  & 1.00 & 0.67--0.69 & 0.24--0.27 & 0.17--0.18 \\
    & Llama & 1.00 & 0.67--0.69 & 0.22--0.25 & 0.17--0.18 \\
NF  & Qwen  & 1.00 & 0.95--0.96 & 0.05--0.07 & 0.19--0.20 \\
    & Llama & 1.00 & 0.94--0.95 & 0.05--0.08 & 0.19--0.20 \\
CIC & Qwen  & 1.00 & 0.99       & 0.06--0.14 & 0.17--0.19 \\
    & Llama & 1.00 & 0.98--0.99 & 0.06--0.13 & 0.30--0.34 \\
\midrule
\multicolumn{6}{@{}l}{\emph{Untuned, original split}} \\
CSE & Llama & 0.99 & 0.79 & 0.12 & 0.07 \\
NF  & Qwen  & 0.84 & 0.96 & 0.00 & 0.03 \\
    & Llama & 0.99 & 1.00 & 0.00 & 0.04 \\
CIC & Qwen  & 0.94 & 0.89 & 0.01 & 0.10 \\
    & Llama & 1.00 & 1.00 & 0.00 & 0.17 \\
\bottomrule
\end{tabular}
\end{table}

\subsection{Feedback loop and reward ablation}

The feedback loop builds preference pairs from the $m=4$ outputs of each prompt: the output with the highest reward is chosen and the one with the lowest rejected, if their rewards differ by at least 0.15, with at most 600 pairs per class. Each round trains a new LoRA adapter with DPO ($\beta=0.1$, learning rate $2\times10^{-5}$, RPO weight 1, one epoch) on top of the previous round's merged model, which also serves as the reference model, and the loop runs for three rounds. The ablations remove one term of the reward. They were run on CSE-CIC-IDS2018 with the earlier version of the reward described in \ref{app:llm-dev}, with the uniform overlap filter applied afterwards.

Table~\ref{tab:appC-abl} shows the results for SAORF. The feedback rounds do not improve on the fine-tuned model, and the third round is worse at the larger top-up size. Removing the hardness term or the memorisation penalty gives the best filtered results. Removing the fidelity term leaves almost no acceptable candidates (611 before and 39 after filtering) and is the worst variant in every setting, so fidelity is the only term whose usefulness the ablation confirms. The preference signal came mainly from the memorisation penalty: without it, the number of preference pairs fell from 730--1,045 to 116, and with it the DPO reward margin stayed below 0.15. The overlap filter raised every variant by 0.04 to 0.09. Only the smaller top-up of 100 flows per class gave results clearly above no augmentation, and that size was chosen after seeing test results, so we do not treat it as a finding.

\begin{table*}[!t]
\centering
\caption{Feedback loop and reward ablation, CSE-CIC-IDS2018, SAORF, original split, rare-class macro-F1 (10 seeds). Columns: rare classes topped up to 100 or 500 flows, without (raw) and with the uniform overlap filter. No augmentation: 0.852; SMOTE: 0.837 (100) and 0.841 (500).}
\label{tab:appC-abl}
\small
\begin{tabular}{@{}lcccc@{}}
\toprule
 & \multicolumn{2}{c}{Top-up 100} & \multicolumn{2}{c}{Top-up 500} \\
\cmidrule(lr){2-3}\cmidrule(l){4-5}
Variant & Raw & Filtered & Raw & Filtered \\
\midrule
Fine-tuned                  & 0.829 & 0.869 & 0.775 & 0.833 \\
Feedback round 1            & 0.816 & 0.871 & 0.769 & 0.845 \\
Feedback round 2            & 0.824 & 0.868 & 0.772 & 0.838 \\
Feedback round 3            & 0.809 & 0.866 & 0.777 & 0.816 \\
Without hardness term       & 0.842 & \textbf{0.880} & 0.799 & 0.830 \\
Without memorisation penalty& 0.826 & 0.874 & 0.774 & \textbf{0.856} \\
Without fidelity term       & 0.805 & 0.840 & 0.762 & 0.813 \\
\bottomrule
\end{tabular}
\end{table*}

\clearpage
\section{External validation on the Westermo dataset}\label{app:westermo}
\setcounter{table}{0}\setcounter{figure}{0}

The Westermo network traffic dataset~\citep{strandberg2023westermo} was recorded for about 90 minutes in a network of twelve hardware devices, at three capture points, and contains benign traffic and six types of events, including legitimate SSH logins and two misconfiguration events. We apply the protocol of Section~\ref{sec:protocol} with the changes in Table~\ref{tab:appD-diff} and without the LLMs. After cleaning, 68,729 flows reduce to 60,229 after removing the misconfiguration events, to 42,821 after de-duplication and to 42,746 after removing 75 conflicting rows, split into 29,952 training and 12,794 test flows. We evaluate two labellings: the two port-scan events merged into one class (main), and kept separate as a stress test of label-defined overlap.

\begin{table}[!htbp]
\centering
\caption{Differences between the Westermo protocol and the main protocol.}
\label{tab:appD-diff}
\footnotesize
\begin{tabular}{@{}>{\raggedright\arraybackslash}p{0.24\linewidth}>{\raggedright\arraybackslash}p{0.33\linewidth}>{\raggedright\arraybackslash}p{0.33\linewidth}@{}}
\toprule
Item & Treatment & Reason \\
\midrule
Labels & Network-security-team labels, which mark only traffic to or from the attacker & The alternative labels mark all traffic during an event as anomalous \\
Misconfigu\-ration events & Removed (8,500 flows) & Not attacks; the affected flows are indistinguishable from normal traffic (purity 0.06--0.09) \\
Legitimate SSH logins & Merged into Benign & Benign by definition \\
Destination port & Set to 0 (nine effective features) & Not present in the flow files \\
Protocol & IANA number; EtherType for non-IP frames & Recorded as text \\
Split & Grouped by flow key (endpoints, protocol, start time at 10\,ms) and stratified by class & The capture points record the same flow; 4,069 distinct rows share a flow key with another row \\
Port scans & Merged (main) or kept separate (stress test) & The two events differ only in the number of scanned devices \\
Rare threshold, target & 2,500 and 3,000, as for NF-UNSW-NB15-v3 & Similar class sizes \\
\bottomrule
\end{tabular}
\end{table}

\begin{table*}[!t]
\centering
\caption{Westermo attack classes: training and test flows and 10-NN class purity of the training flows.}
\label{tab:appD-purity}
\small
\begin{tabular}{@{}llrrcl@{}}
\toprule
Labelling & Class & Train & Test & Purity & Main neighbour \\
\midrule
Merged   & SSH brute force   & 1,960 & 823 & 0.97 & Benign \\
         & Port scan         & 1,638 & 687 & 0.99 & Benign \\
         & Man in the middle & 476   & 213 & 0.85 & Benign \\
\midrule
Separate & SSH brute force   & 1,971 & 812 & 0.97 & Benign \\
         & Port scan, multi  & 1,478 & 614 & 0.91 & Port scan, single \\
         & Man in the middle & 476   & 213 & 0.85 & Benign \\
         & Port scan, single & 159   & 72  & 0.23 & Port scan, multi \\
\bottomrule
\end{tabular}
\end{table*}

Table~\ref{tab:appD-res} gives the results. With merged port scans, all rare classes are close to separable. No source improves on no augmentation: with the random forests the differences are at most 0.002, with LightGBM and XGBoost every source is significantly lower ($-0.003$ to $-0.006$, $p=0.002$), and benign false positives rise from 7--13 to 12--18 per 10,000 flows. The threshold-only baseline selects $\alpha=0$ in 30 of 40 runs, so the training data alone indicate that no shift is needed. With separate port scans, only SAORF gains from reweighting (ROS $+0.020$, class weight $+0.017$, $p=0.002$), and the threshold-only baseline gains more ($+0.030$; $+0.010$ over ROS, $p=0.002$). On SAORF the F1 of the single-device scan rises from 0.24 to 0.34 with ROS and 0.38 with the threshold-only baseline, while that of the multi-device scan falls from 0.93 to 0.92 and 0.91; with the other detectors the multi-device scan loses 0.008 to 0.038. ROS lowers PR-AUC with all four detectors. The LLMs were not run: with merged labels there is nothing to gain, and with separate labels the overlap is defined by the number of scanned devices, which no single flow reveals.

\begin{table*}[!t]
\centering
\caption{Westermo results: rare-class macro-F1 (10 seeds) and, in parentheses, benign false positives per 10,000 flows. Last column: rare-class PR-AUC without augmentation / with ROS.}
\label{tab:appD-res}
\footnotesize
\setlength{\tabcolsep}{3pt}
\begin{tabular}{@{}lccccccc@{}}
\toprule
Detector & None & CW & ROS & SMOTE & ps & cvps & PR-AUC \\
\midrule
\multicolumn{8}{@{}l}{\emph{Port scans merged}}\\
SAORF    & 0.972{\scriptsize\,(10.9)} & \textbf{0.973}{\scriptsize\,(16.1)} & 0.970{\scriptsize\,(15.3)} & 0.971{\scriptsize\,(15.3)} & 0.966{\scriptsize\,(26.5)} & 0.972{\scriptsize\,(11.4)} & 0.993 / 0.992 \\
RF-grid  & 0.971{\scriptsize\,(12.8)} & \textbf{0.972}{\scriptsize\,(16.3)} & 0.970{\scriptsize\,(16.2)} & 0.971{\scriptsize\,(18.0)} & 0.962{\scriptsize\,(31.9)} & 0.971{\scriptsize\,(14.6)} & 0.990 / 0.991 \\
LightGBM & \textbf{0.979}{\scriptsize\,(9.0)} & 0.977{\scriptsize\,(13.5)} & 0.974{\scriptsize\,(11.9)} & 0.974{\scriptsize\,(12.5)} & 0.976{\scriptsize\,(15.4)} & 0.979{\scriptsize\,(9.8)} & 0.996 / 0.995 \\
XGBoost  & \textbf{0.979}{\scriptsize\,(7.2)} & 0.973{\scriptsize\,(14.5)} & 0.973{\scriptsize\,(12.8)} & 0.973{\scriptsize\,(13.3)} & 0.973{\scriptsize\,(16.3)} & 0.978{\scriptsize\,(7.6)} & 0.996 / 0.994 \\
\midrule
\multicolumn{8}{@{}l}{\emph{Port scans separate}}\\
SAORF    & 0.774{\scriptsize\,(11.3)} & 0.791{\scriptsize\,(19.3)} & 0.794{\scriptsize\,(17.3)} & 0.788{\scriptsize\,(18.2)} & 0.786{\scriptsize\,(26.1)} & \textbf{0.804}{\scriptsize\,(14.3)} & 0.824 / 0.810 \\
RF-grid  & 0.794{\scriptsize\,(15.4)} & 0.787{\scriptsize\,(19.4)} & 0.789{\scriptsize\,(18.7)} & 0.786{\scriptsize\,(19.7)} & 0.789{\scriptsize\,(29.4)} & \textbf{0.795}{\scriptsize\,(22.0)} & 0.826 / 0.808 \\
LightGBM & \textbf{0.804}{\scriptsize\,(7.2)} & 0.800{\scriptsize\,(21.7)} & \textbf{0.804}{\scriptsize\,(11.3)} & 0.799{\scriptsize\,(14.2)} & 0.800{\scriptsize\,(21.7)} & 0.800{\scriptsize\,(17.5)} & 0.832 / 0.821 \\
XGBoost  & \textbf{0.803}{\scriptsize\,(10.8)} & 0.798{\scriptsize\,(16.3)} & 0.796{\scriptsize\,(14.2)} & 0.800{\scriptsize\,(13.1)} & 0.795{\scriptsize\,(15.4)} & 0.797{\scriptsize\,(15.4)} & 0.825 / 0.824 \\
\bottomrule
\end{tabular}
\end{table*}

The limitations of this check are a single capture of about 90 minutes, the missing port field, the removal of the misconfiguration events and a single rare class that overlaps (72 test flows).

\clearpage
\section{Implementation and reproducibility}\label{app:impl}
\setcounter{table}{0}\setcounter{figure}{0}

\textbf{Hardware and software.} LLM fine-tuning, preference optimisation and sampling ran on a server with two NVIDIA A10 GPUs (24\,GB) with PyTorch 2.5.1 (CUDA 12.4), Transformers 4.46.3, PEFT 0.13.2, TRL 0.12.2, Accelerate 1.1.1 and vLLM 0.6.4. Every fine-tuning and DPO run used a single GPU; sampling ran one independent vLLM instance per GPU, each on half of the prompts. Detector training, augmentation and evaluation ran on CPU nodes with scikit-learn, LightGBM, XGBoost, imbalanced-learn and SDV.

\textbf{Compute.} Fine-tuning on the rare-class set of CSE-CIC-IDS2018 (one epoch) took about 17 minutes on one A10, generating 12,000 candidates about 24 minutes on two A10s, and one DPO round about 20 minutes. Rebuilding the fine-tuning data, model and candidates for three datasets $\times$ three repeated splits, plus GReaT, took 19 hours on one A10; the complete Llama run (fifteen fine-tuning or untuned generation tasks) took 12.7 hours on two A10s. A single detector fit on the compact features takes seconds to about a minute on two CPU cores; the evaluation ran in batches of a few hundred tasks, each taking about one to one and a half hours on a 128-core node.

\textbf{Issues that affect reproduction.} Three problems changed results silently and are worth avoiding. (i) On our server, splitting a model across the two GPUs produced wrong forward passes (answer loss 12.9--14.3 instead of 0.8--1.5 on one GPU) because of faulty peer-to-peer communication; we therefore restrict each training process to one visible GPU and disable peer-to-peer transfers. A process that sees two GPUs is wrapped by the Trainer in data parallelism and fails in the same way. (ii) In vLLM 0.6.x, a fixed per-request seed made 75--97\% of the $m$ samples of a prompt identical; we set the seed only when the engine is created and check the within-prompt duplicate rate. (iii) In Transformers 4.46, a custom loss receives the number of items in the batch and is no longer divided by the gradient-accumulation steps; a custom loss must normalise by that number.

\textbf{Seeds.} Splits use seed 2026 (original) and $2026+r$ for repeated split $r$; detector seeds are $0$--$9$ on the original split and $0$--$4$ on repeated splits; augmentation samples are redrawn per detector seed from a fixed candidate pool. The configuration, scripts and result files needed to reproduce the tables and figures are available at \url{https://github.com/huihengli/prior-shift-ids}; the datasets must be obtained from their publishers.

\clearpage

\bibliographystyle{cas-model2-names}
\bibliography{2026jisa}

\end{document}